\pdfoutput=1
\documentclass[journal]{IEEEtran}

\usepackage{cite}
\usepackage{amsmath,amssymb,amsfonts}
\usepackage{graphicx}
\usepackage{booktabs}
\usepackage{multirow}
\usepackage{array}
\usepackage{textcomp}
\usepackage[table]{xcolor}
\usepackage{url}
\usepackage{placeins}
\usepackage{microtype}
\usepackage[hidelinks]{hyperref}

\graphicspath{{figs/}}

\newcommand{\R}{\mathbb{R}}
\newcommand{\vect}[1]{\boldsymbol{#1}}
\newcommand{\mat}[1]{\mathbf{#1}}
\newcommand{\vocaxis}{\textsc{VocAxis}}
\newcommand{\vocaxislr}{\textsc{VocAxis-LR}}
\newcommand{\ddev}{D_{\mathrm{dev}}}
\newcommand{\oodseven}{\text{OOD-7}}
\newcommand{\oursrow}{\rowcolor{gray!15}}

\begin{document}
\bstctlcite{IEEEexample:BSTcontrol}

\title{VocAxis: A Vocoder Axis for Speech Deepfake Detection Using Whitened Representations from Frozen Self-Supervised Encoders}

\author{Ruikang~Zhan, Yuanjun~Zhao, Pengcheng~Gong, and~Yuntao~Wu%
\thanks{This work was supported by the Plan Innovation of Hubei Province under Grants 2024BAA005, 2025BAA002, and 2026EIA086. \textit{(Corresponding authors: Yuanjun Zhao and Yuntao Wu.)}}%
\thanks{Ruikang Zhan is with the School of Electrical and Information Engineering, Wuhan Institute of Technology, Wuhan 430205, China (e-mail: kairot.zhan@gmail.com).}%
\thanks{Yuanjun Zhao, Pengcheng Gong, and Yuntao Wu are with the School of Computer Science and Engineering, Wuhan Institute of Technology, Wuhan 430205, China (e-mail: 24071111@wit.edu.cn; gpcheng03@163.com; ytwu@wit.edu.cn).}}

\markboth{IEEE Transactions on Audio, Speech and Language Processing,~Vol.~XX, No.~X, 2026}%
{Zhan \MakeLowercase{\textit{et al.}}: VocAxis for Generalizable Speech Deepfake Detection}

\IEEEoverridecommandlockouts
\maketitle

\begin{abstract}
Speech deepfake detectors trained on a limited range of spoofing attacks often generalize poorly to unseen corpora, because speaker, content, and channel variations dominate raw self-supervised learning (SSL) representations. To address this problem, this paper proposes \vocaxis{}, a lightweight detection framework built on a frozen SSL encoder that isolates neural vocoding cues in a whitened representation space. Specifically, we first whiten the layerwise representations using bona fide reference utterances from four corpora to equalize normal speech variability. At each layer, we then estimate a \emph{vocoder axis} as the dominant direction of the paired differences between whitened reference utterances and their copies resynthesized by two neural vocoders, without using existing spoofing datasets or target-domain labels. Based on these fixed axes, we derive a training-free axis score (zero trainable parameters) by averaging standardized axial projections across layers, and formulate \vocaxis{} as a linear classifier (24,601 trainable parameters for XLS-R 300M) combining weighted axial projections with a single learned direction in the orthogonal residual subspace. Experimental results across seven out-of-domain test sets demonstrate that the training-free score alone achieves a mean equal error rate (EER) of 10.50\%, surpassing the best of seven released ASVspoof 2019 LA systems (13.36\%). \vocaxis{} further lowers the mean EER to 7.95\%, versus 13.99\%--15.31\% for three detectors fine-tuned on the same data, and retains 8.96\% under leave-one-corpus-out evaluation. Finally, channel analysis confirms that narrowband transmission and lossy compression shift bona fide speech along the vocoder axes, and that RawBoost mitigates the resulting false alarms without updating the encoder.
\end{abstract}


\section{Introduction}\label{sec:intro}
\IEEEPARstart{A}{lthough} speech spoofing countermeasures achieve low equal error rates (EERs) on matched data, performance often deteriorates when training and evaluation corpora differ, particularly when training covers few attack types. Borodin et al.~\cite{borodin2026aasist4} reported a median aggregated EER of 21.0\% for systems trained exclusively on the ASVspoof 2019 logical access (19LA) training set and found little improvement between 2023 and 2026.

Two approaches to improving cross-corpus generalization have received considerable attention. One is to increase the diversity of training data: AntiDeepfake~\cite{ge2025antideepfake} and AASIST4~\cite{borodin2026aasist4}, for example, achieve low pooled EERs using tens of thousands of hours of speech, but collecting spoofed speech on this scale is costly. An alternative is to exploit the representations learned by self-supervised learning (SSL) models and train a lightweight classifier on a frozen encoder~\cite{pascu2024towards}. However, although frozen SSL representations retain rich acoustic and prosodic cues to spoofing, they also encode variations in speaker identity, phonetic content, and recording conditions. Separating these nuisance variations from synthesis artifacts remains challenging, particularly when only a limited range of spoofing attacks is available for training.

Patil et al.~\cite{patil2026frozen} found that the directions separating the centroids of bona fide and spoofed speech embeddings exhibit little alignment across corpora. One possible explanation is that corpus-dependent variations in bona fide speech obscure the changes introduced by speech synthesis. This observation raises a central question: can a common direction associated with neural vocoding be isolated once the normal variability of bona fide speech is accounted for?

\begin{figure}[t]
    \centering
    \includegraphics[width=\columnwidth]{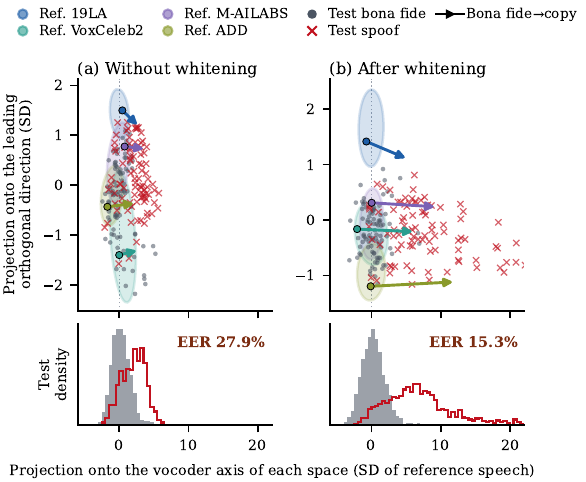}
    \caption{Projections of layer-19 XLS-R 300M representations before and after whitening. Ellipses show two standard deviations (SDs) for each reference corpus. Arrows connect one utterance per corpus to its vocoded copy. The scatter plots show 90 bona fide and 90 spoofed utterances from ITW, MLAAD, and ADD23 R1. The horizontal axis is the leading direction of the vocoder-induced differences in each space. The vertical axis is the direction of greatest residual variance in the reference speech. Both axes are scaled in units of the corresponding reference SD. The lower panels show the projected distributions and EERs for 1,500 bona fide and 1,500 spoofed test utterances. The EER for these utterances decreases from 27.9\% before whitening~(a) to 15.3\% after whitening~(b).}
    \label{fig:scatter}
\end{figure}

To answer this question, we examine the layerwise representations of a frozen SSL encoder such as XLS-R 300M~\cite{babu2022xlsr} from a geometric perspective (Fig.~\ref{fig:scatter}). In the raw feature space, the direction of the vocoder-induced shift coincides with directions of high variance in bona fide speech, causing the projections of bona fide and spoofed utterances to overlap substantially (Fig.~\ref{fig:scatter}a). Rather than relying on large spoofed corpora or end-to-end fine-tuning, our key idea is to separate normal speech variability from synthesis-induced displacement in two offline steps. First, we estimate a per-layer whitening transform using bona fide reference utterances from four diverse corpora, equalizing nuisance variance across directions without using any spoofed data. Second, we resynthesize each reference utterance with two public neural vocoders~\cite{wang2023vocoder} and measure the paired difference between each vocoded copy and its original utterance in the whitened space. Because utterance pairing controls for speaker identity, linguistic content, and recording channel, the leading direction of these paired shifts---which we term the \emph{vocoder axis}---isolates the systematic displacement caused by neural vocoding. After whitening, unseen spoofed utterances consistently project further along this axis than bona fide speech (Fig.~\ref{fig:scatter}b).

Unlike prior studies that use vocoded copies solely as data augmentation or contrastive training targets~\cite{wang2023vocoder,wang2024largescale}, we use paired copies to define fixed geometric axes directly in the frozen encoder space without using existing spoofing datasets or target-domain labels. This formulation allows the discriminative strength of the vocoder axes to be assessed independently via a training-free score that averages standardized axial projections across layers. Building on the same geometry, we propose \vocaxis{}, a compact linear back end for a frozen SSL encoder (Fig.~\ref{fig:pipeline}). At each layer, the whitened utterance vector is decomposed into its projection onto the fixed vocoder axis and a residual component orthogonal to that axis. \vocaxis{} combines learned per-layer weights on the axial projections with a single learned direction operating on the orthogonal residuals, requiring only 24,601 trainable parameters on frozen XLS-R 300M (approximately 0.008\% of a fine-tuned detector). Moreover, viewing channel distortions through the same geometric lens reveals why narrowband telephony and lossy compression induce false alarms on bona fide speech (by displacing bona fide representations along the vocoder axes) and shows how waveform augmentation (RawBoost~\cite{tak2022rawboost}) counteracts these shifts while keeping the encoder frozen.

The main contributions of this work are as follows.
\begin{enumerate}
    \item \textit{Label-Free Vocoder Axis in Whitened SSL Space}: We uncover a consistent direction associated with neural vocoding across layers of a frozen SSL encoder after equalizing bona fide speech variability via four-corpus whitening. This direction is consistent across estimation procedures and directly supports a training-free detector (zero trainable parameters) without using existing spoofing datasets.
    \item \textit{Lightweight Axial--Residual Classifier} (\vocaxis{}): We propose \vocaxis{}, a compact linear classifier (24,601 trainable parameters on frozen XLS-R 300M) that combines weighted projections onto the fixed vocoder axes with a single learned direction in their orthogonal complement, retaining strong generalization even when classifier training is restricted to 19LA alone.
    \item \textit{Geometric Analysis of Channel Effects}: We demonstrate that narrowband transmission and lossy compression shift bona fide speech positively along the fixed vocoder axes, directly linking telephony false alarms to this geometry and showing that RawBoost mitigates them without updating the encoder.
    \item \textit{Comprehensive Cross-Corpus Validation}: Experimental results across 12 evaluation benchmarks, an external social media corpus (Fake Speech Wild), and two SSL encoders (XLS-R 300M and WavLM-Large) confirm strong out-of-domain generalization. Across seven out-of-domain test sets (\oodseven{}), the training-free score achieves a mean EER of 10.50\%, surpassing all seven released 19LA-trained systems (best 13.36\%); \vocaxis{} further reduces the mean EER to 7.95\% (8.96\% under leave-one-corpus-out evaluation and 8.44\% when trained on 19LA alone), compared with 13.99\%--15.31\% for three detectors fine-tuned on the same data.
\end{enumerate}

The rest of this paper is organized as follows. Section~\ref{sec:related} reviews related work, Section~\ref{sec:method} presents \vocaxis{}, Section~\ref{sec:setup} details the setup, Section~\ref{sec:results} reports main results, Sections~\ref{sec:analysis} and~\ref{sec:ablation} provide analyses and ablations, Section~\ref{sec:discussion} discusses limitations, and Section~\ref{sec:conclusion} concludes. Inference code, evaluation scripts, and trained weights are available at \url{https://github.com/ZeitReisendeKairot/VocAxis_public}; training code will be released upon acceptance.

\section{Related Work}\label{sec:related}
This section reviews three lines of research closely related to our work. Section~\ref{sec:related}-A surveys SSL front ends, jointly fine-tuned countermeasures, and lightweight frozen-encoder probes. Section~\ref{sec:related}-B discusses copy-synthesis data generation and large-scale multi-corpus training. Finally, Section~\ref{sec:related}-C covers bona fide speech modeling, feature whitening, and channel-induced distortions.

\subsection{SSL Front Ends and Back-End Classifiers}
Many speech spoofing countermeasures jointly fine-tune an SSL front end and a neural back end~\cite{wang2022ssl}. Tak et al.~\cite{tak2022wav2vec} combined XLS-R 300M~\cite{babu2022xlsr} with AASIST~\cite{jung2022aasist} and RawBoost~\cite{tak2022rawboost}. Subsequent studies investigated layer selection (XLSR-SLS)~\cite{zhang2024sls}, temporal--channel modeling (XLSR-Conformer-TCM)~\cite{truong2024tcm}, state space models (XLSR-Mamba)~\cite{xiao2024xlsrmamba}, and gradient alignment during dual-path training (DPDA-GA)~\cite{truong2026dpda}. Fine-tuning these systems requires updating more than 300 million parameters, which increases the risk of overfitting when few spoofing attacks are available for training.

An alternative is to freeze the SSL front end and train only a lightweight classifier. Pascu et al.~\cite{pascu2024towards} showed that a logistic-regression probe with fewer than 2,000 parameters on frozen wav2vec 2.0 embeddings improves cross-corpus calibration over waveform models, while Hurt et al.~\cite{hurt2026characterizing} paired frozen XEUS and XLSR-53 encoders with lightweight back ends. Consistent with layerwise analyses showing strong spoofing cues in lower and intermediate layers~\cite{elkheir2025layerwise}, these findings motivate layerwise fusion~\cite{xiao2025layerwise} and probing-guided layer selection~\cite{beheshti2026probing}. Recent work also examines the geometry of frozen SSL spaces: Patil et al.~\cite{patil2026frozen} estimated differences between class centroids and reported low or negative cosine similarities across corpora ($-0.24$ to $+0.10$); Negroni et al.~\cite{negroni2026geometric} analyzed transfer via linear discriminant proxies; Xiao et al.~\cite{xiao2026esp} decomposed decisions across evidence subspaces; and Umar et al.~\cite{umar2026mechanistic} uncovered sparse autoencoder directions linked to synthesis artifacts in frozen WavLM states.

While jointly fine-tuned systems excel under matched conditions~\cite{borodin2026aasist4}, updating hundreds of millions of parameters risks overfitting when attack diversity is limited. Freezing the encoder reduces this risk; however, the central challenge shifts to isolating spoofing cues from speaker, linguistic, and channel variations.

\subsection{Copy-Synthesis Data and Large-Scale Training}
Wang and Yamagishi~\cite{wang2023vocoder} used neural vocoders to resynthesize bona fide utterances and treated the resulting copies as spoofed training examples. They subsequently applied this procedure to more than 9,000~h of VoxCeleb2 speech for continued SSL training~\cite{wang2024largescale}. Recent work has also investigated training on multiple corpora. AntiDeepfake~\cite{ge2025antideepfake} post-trains SSL encoders on 56,000 hours of bona fide speech and 18,000 hours of spoofed audio, while AASIST4~\cite{borodin2026aasist4} trains W2V-BERT 2.0 on roughly 26,000 hours across 42 corpora (4.05\% pooled EER on 15 benchmarks). Performance still varies substantially across evaluation corpora~\cite{dowerah2026dfarena,dao2026comparison} and depends on the sources of bona fide training speech~\cite{skryjova2026german}. This dependence motivates our use of multiple corpora to estimate the variability of bona fide speech.

\subsection{Bona Fide Modeling, Whitening, and Channel Effects}
One-class approaches model bona fide speech to help detect unseen attacks. Examples include OC-Softmax~\cite{zhang2021ocsoftmax}, the speaker-aware SAMO objective~\cite{ding2023samo}, and prediction of latent trajectories from bona fide speech~\cite{weber2026trajectory}. The Mahalanobis distance has been used for out-of-distribution detection~\cite{lee2018mahalanobis} and for monitoring distribution shifts in speech spoofing countermeasures~\cite{prokes2026drift}. MLN-WavLM~\cite{niekurzak2026mln} standardizes the outputs of each layer of a frozen WavLM Base+ encoder and estimates a covariance matrix using Ledoit--Wolf shrinkage~\cite{ledoit2004well} on bona fide speech from 19LA. Its multilayer Mahalanobis score requires no trainable parameters and yields an EER of 22.12\% on ASVspoof 2021 Deepfake (DF). This score measures distance from the bona fide mean without retaining the direction of the deviation.

In real-world deployment, telephony channels and lossy codecs remain major sources of error~\cite{liu2023asvspoof2021,muller2022itw,berisha2025why}, and even benign processing, such as speech restoration, can trigger false alarms~\cite{bokkahallisatish2026what}. Channel simulation~\cite{chen2021channel} and RawBoost~\cite{tak2022rawboost} are widely used to improve the robustness of fine-tuned models to these distortions. Moreover, Elabid and Arar~\cite{elabid2026silence} showed that leading and trailing silence in 19LA bona fide utterances can act as a shortcut across frozen SSL layers. We examine whether channel distortions shift the representations of bona fide utterances along the same directions as vocoding.

\section{Method: VocAxis}\label{sec:method}

\begin{figure*}[t]
    \centering
    \includegraphics[width=\textwidth]{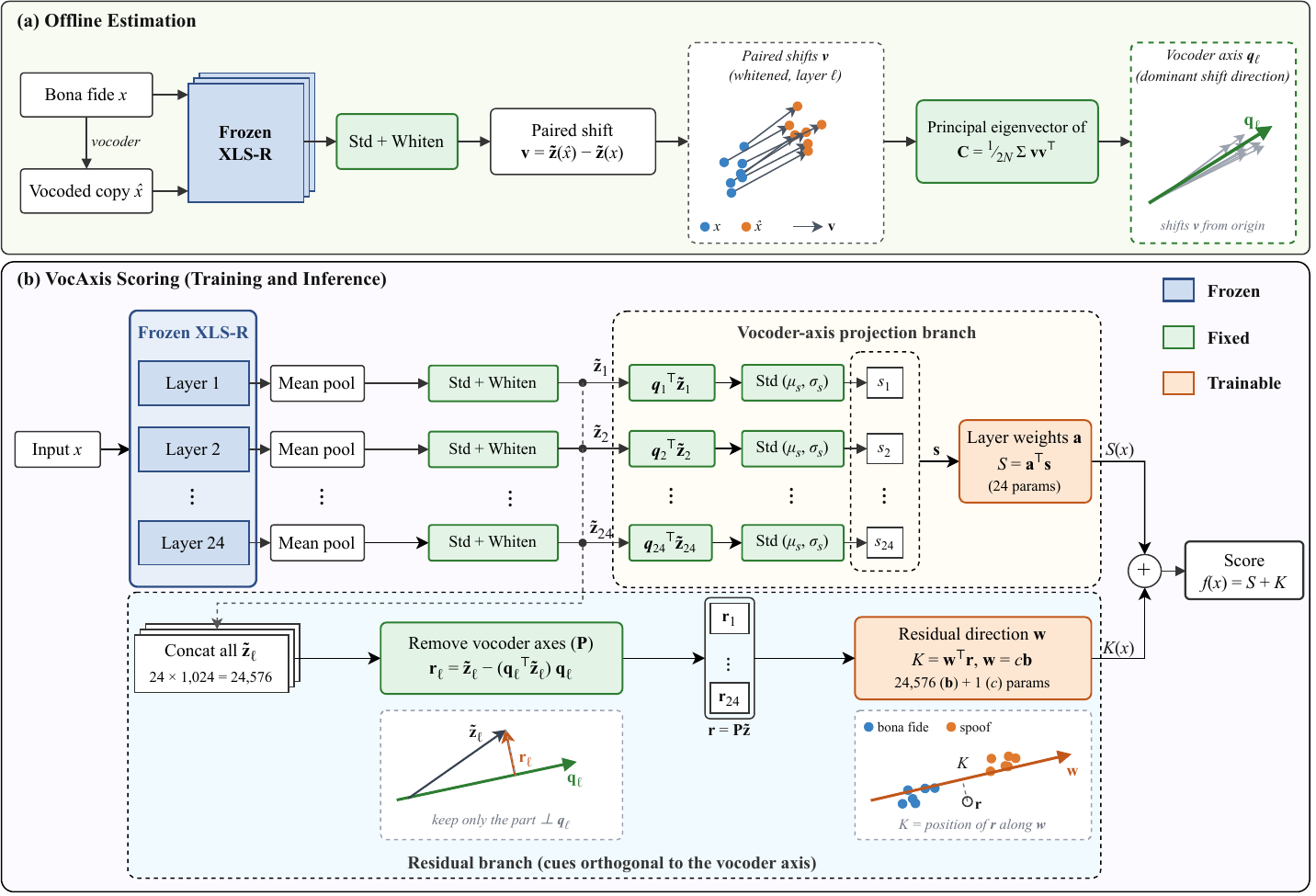}
    \caption{The proposed \vocaxis{} countermeasure. (a)~For each layer, we estimate the whitening transform from bona fide reference speech. We obtain the vocoder axis $\vect{q}_\ell$ as the principal eigenvector of the uncentered second-moment matrix of the paired differences. (b)~The SSL encoder, the whitening transforms, and the axes remain fixed. The vocoder-axis branch combines the standardized projections $s_\ell$ with layer weights $\vect{a}$; the residual branch removes the axial components and scores the remainder along one learned direction $\vect{w} = c\,\vect{b}$. For XLS-R 300M, the classifier has 24,601 trainable parameters. The scatter plots in~(a) and the insets in~(b) are schematic.}
    \label{fig:pipeline}
\end{figure*}

In this section, we present the proposed \vocaxis{} countermeasure (Fig.~\ref{fig:pipeline}), which operates on a frozen SSL front end. As in multilayer pooling methods such as MHFA~\cite{peng2023mhfa}, the back end combines information across frames and transformer layers, but uses temporal averaging, fixed per-layer whitening transforms, fixed vocoder axes, and a compact linear classifier; the transforms and axes are estimated once offline before classifier training. Specifically, Section~\ref{sec:method}-A describes frozen layerwise feature extraction, Section~\ref{sec:method}-B introduces four-corpus bona fide whitening, Section~\ref{sec:method}-C formulates copy-synthesis vocoder-axis estimation, Section~\ref{sec:method}-D defines the training-free and \vocaxis{} scoring heads, and Section~\ref{sec:method}-E summarizes the training data, augmentation, and implementation details.

\subsection{Layerwise Feature Extraction with a Frozen Encoder}
Because lower and intermediate transformer layers also carry informative spoofing cues~\cite{elkheir2025layerwise}, we extract representations from all transformer layers rather than the final state alone. Each 16~kHz single-channel utterance $x$ is divided into 3~s segments with a 1.5~s shift; utterances shorter than 3~s are repeat-padded to fill one segment, while longer utterances retain at most four uniformly spaced segments. After zero-mean, unit-variance normalization per segment, the audio is passed through the frozen encoder. Our primary backbone is XLS-R 300M~\cite{babu2022xlsr} ($N_L = 24$ transformer layers, dimension $C = 1{,}024$, excluding convolutional layer~0), and transfer to WavLM-Large~\cite{chen2022wavlm} is evaluated in Section~\ref{sec:wavlm}. At each layer $\ell \in \{1,\dots,N_L\}$, averaging frame-level activations within each segment and then across segments yields one utterance-level vector $\vect{h}_\ell(x) \in \R^{C}$. Motivated by~\cite{elkheir2025layerwise}, we consider two layer sets for the trainable classifier (all 24 layers and the lower 12 layers), where selection on the development set $\ddev$ chooses $\mathcal{L} = \{1,\dots,24\}$ for XLS-R 300M and $\mathcal{L} = \{1,\dots,12\}$ for WavLM-Large.

\subsection{Whitening Using Bona Fide Speech}
The variability of SSL representations of bona fide speech reflects differences in speaker, linguistic content, language, and recording conditions. We estimate this variability from a reference set $\mathcal{R}$ of 11,809 bona fide utterances drawn from the 19LA training set~\cite{wang2020asvspoof2019}, the VoxCeleb2 development set~\cite{chung2018voxceleb2}, M-AILABS~\cite{mailabs} in eight languages, and the ADD 2022 training set~\cite{yi2022add}.

For each layer $\ell$, we standardize each feature dimension over $\mathcal{R}$ as $\vect{z}_\ell(x) = (\vect{h}_\ell(x) - \vect{\mu}_\ell)/(\vect{\sigma}_\ell + \epsilon_z)$ and estimate a well-conditioned covariance matrix $\hat{\mat{\Sigma}}_\ell \in \R^{C \times C}$ using the Ledoit--Wolf shrinkage estimator~\cite{ledoit2004well}. Using its Cholesky factor $\hat{\mat{\Sigma}}_\ell = \mat{L}_\ell \mat{L}_\ell^\top$, we compute the whitened vector
\begin{equation}
    \tilde{\vect{z}}_\ell(x) = \mat{L}_\ell^{-1}\vect{z}_\ell(x) \in \R^{C}.
\end{equation}
The transform whitens the features with respect to the estimated covariance of bona fide speech (Fig.~\ref{fig:scatter}b).

\subsection{Estimating the Vocoder Axis by Copy Synthesis}
Whitening alone does not identify the direction in which vocoding displaces the representations. Following~\cite{wang2023vocoder}, we resynthesize each reference utterance using HiFi-GAN and SpeechT5 HiFi-GAN (Section~\ref{sec:setup}). We retain the $N_{\mathrm{ref}} = 11{,}771$ utterances for which both copies pass the alignment check in Table~\ref{tab:datasets}. This yields 23,542 vocoded utterances $\hat{x}_{i,v}$, where $v \in \{1,2\}$ indexes the vocoder. Pairing each utterance with its own resynthesis controls for speaker identity and linguistic content. We define the layerwise displacement in the whitened space as
\begin{equation}
    \vect{v}_{i,v,\ell} = \tilde{\vect{z}}_\ell(\hat{x}_{i,v}) - \tilde{\vect{z}}_\ell(x_i) \in \R^{C}.
\end{equation}
From these shifts, we form the uncentered second-moment matrix $\mat{C}_{v,\ell} = \frac{1}{2N_{\mathrm{ref}}}\sum_{i,v}\vect{v}_{i,v,\ell}\vect{v}_{i,v,\ell}^\top$ and define the layer-$\ell$ \emph{vocoder axis} $\vect{q}_\ell \in \R^{C}$ ($\|\vect{q}_\ell\|_2 = 1$) as the unit eigenvector associated with its largest eigenvalue. We orient this vector so that vocoded speech projects in the positive direction. The mean paired displacement and the principal direction obtained after random re-pairing both align closely with $\vect{q}_\ell$. In layers 3--24, the absolute cosine similarity is at least 0.99 for both estimates (Section~\ref{sec:ablation}-B). For any utterance $x$, its standardized signed projection onto $\vect{q}_\ell$ is
\begin{equation}
    s_\ell(x) = \frac{\tilde{\vect{z}}_\ell(x)^\top \vect{q}_\ell - \mu_{s,\ell}}{\sigma_{s,\ell} + \epsilon_s},
\end{equation}
where $\mu_{s,\ell}$ and $\sigma_{s,\ell}$ are the mean and standard deviation, respectively, of the projections of the bona fide reference utterances in $\mathcal{R}$ onto $\vect{q}_\ell$.

\subsection{Scoring Heads}
Let $\vect{s}(x) = [s_\ell(x)]_{\ell \in \mathcal{L}}^\top \in \R^L$ and $\tilde{\vect{z}}(x) = [\tilde{\vect{z}}_\ell(x)]_{\ell \in \mathcal{L}} \in \R^D$, where $D = LC$. We consider two ways of computing an utterance-level detection score.
\begin{enumerate}
    \item \textbf{Training-Free Axis Score (0 trainable parameters)}: To assess the vocoder axes without training a classifier, we take the unweighted mean of the standardized projections across all 24 layers. The resulting score is
    \begin{equation}
        f_{\mathrm{TF}}(x) = \frac{1}{|\mathcal{L}|}\sum_{\ell \in \mathcal{L}} s_\ell(x), \quad \mathcal{L} = \{1,\dots,24\}.
    \end{equation}
    This score uses only statistics estimated from the reference utterances and their vocoded copies. It requires no parameter selection on development or evaluation data.
    \item \textbf{\vocaxis{} (24,601 parameters for $L=24$)}: To allow the contribution of each layer to vary, we learn a weight vector $\vect{a} \in \R^L$ for the standardized projections. A second term captures information in the subspace orthogonal to the columns of $\mat{Q}$. Let $\mat{Q} = \mathrm{blockdiag}(\vect{q}_\ell)_{\ell \in \mathcal{L}} \in \R^{D \times L}$ and let $\mat{P} = \mat{I}_D - \mat{Q}\mat{Q}^\top$ denote the orthogonal projector onto the complement of the column space of $\mat{Q}$. The score has no bias term and is given by
    \begin{equation}\label{eq:vocaxis}
        f_{\mathrm{VocAxis}}(x) = \underbrace{\vect{a}^\top\vect{s}(x)}_{S(x)} + \underbrace{c\,(\mat{P}\vect{b})^\top\tilde{\vect{z}}(x)}_{K(x)},
    \end{equation}
    where $\vect{b} \in \R^{D}$ and scalar $c$ parameterize the residual direction ($L + D + 1 = 24{,}601$ parameters). Because $\mat{P}$ is a symmetric projector, $K(x) = c\,\vect{b}^\top\mat{P}\tilde{\vect{z}}(x)$, that is, a learned direction applied to the axis-free residual $\mat{P}\tilde{\vect{z}}(x)$ (Fig.~\ref{fig:pipeline}b). We minimize the following weighted binary cross-entropy loss with an optional squared $\ell_2$ penalty on $c\,\vect{b}$:
    \begin{equation}
        \mathcal{L}(\vect{a},\vect{b},c) = \frac{\sum_i w_i\,\ell_{\mathrm{BCE}}(f_{\mathrm{VocAxis}}(x_i), y_i)}{\sum_i w_i} + \lambda\|c\,\vect{b}\|_2^2.
    \end{equation}
    The penalty is applied to $c\,\vect{b}$ before projection, whereas only $c\,\mat{P}\vect{b}$ enters the residual score. Here, $w_i$ is the weight assigned to utterance $i$, $y_i$ is its binary class label, and $\lambda$ controls the strength of regularization.
\end{enumerate}

For $\lambda = 0$,~\eqref{eq:vocaxis} is a reparameterization of a linear classifier without a bias term on the whitened features $\tilde{\vect{z}}(x)$. Section~\ref{sec:ablation}-B examines how the choice of axis affects performance when vocoded copies are included in or excluded from classifier training. For comparison, we fit an $\ell_2$-regularized logistic regression model (\vocaxislr{}) to the same whitened features. With 24 layers, the model has 24,577 parameters, including a bias term.

\subsection{Training Data, Augmentation, and Implementation Details}
Table~\ref{tab:datasets} lists all data. We combine 25,380 utterances from the 19LA training set, 11,771 bona fide reference utterances, and 23,542 vocoded copies, giving 60,693 training utterances. All attack examples other than the vocoded copies come from the 19LA training set. We generate two independently augmented versions of each training utterance using RawBoost~\cite{tak2022rawboost} (configuration~5), yielding 182,079 feature vectors together with the original utterances. The 19LA data, bona fide reference utterances, and vocoded copies account for 50\%, 25\%, and 25\% of the total training weight, respectively. Section~\ref{app:rawboost} gives the augmentation parameters. Reference statistics are estimated strictly from unaugmented speech, and no augmentation is applied during development or evaluation.

\textit{Implementation details.} Sample standard deviations use $N-1$ degrees of freedom, with $\epsilon_z = 10^{-8}$ and $\epsilon_s = 10^{-12}$ for numerical stability. We train \vocaxis{} for up to 60 epochs using Adam~\cite{kingma2015adam} (learning rate $10^{-2}$, mini-batch size 256) across three random seeds, initializing $\vect{a} = \vect{0}$, $\vect{b} \sim \mathcal{N}(\vect{0}, \mat{I}/D)$, and $c \sim \mathcal{N}(0,1)$. The regularization coefficient $\lambda \in \{0, 0.01, 0.1, 1, 10\}$, the layer set, and the stopping epoch are selected on $\ddev$, which chooses all 24 layers and $\lambda = 0$ for XLS-R 300M. \vocaxislr{} is fitted via L-BFGS~\cite{liu1989lbfgs}, with $C_{\mathrm{reg}} \in \{10^{-3},10^{-2},10^{-1},1\}$ selected on $\ddev$. The \vocaxis{} classifier has approximately 0.008\% as many trainable parameters as the fine-tuned XLS-R + AASIST system. Given precomputed features, training takes approximately 2.5~min on an Intel Core i9-12900KF CPU (eight threads), and scoring 10,000 feature vectors takes 31~ms. Feature extraction with frozen XLS-R runs at 11.4 utterances/s on a single RTX 5090 D v2 GPU. Fine-tuning XLS-R + AASIST takes approximately 11~min per epoch.

\section{Experimental Setup}\label{sec:setup}

\begin{table}[t]
\centering
\caption{Data Used for Classifier Training, Reference Statistics, Model Selection, and Evaluation on 12 Test Sets}
\label{tab:datasets}
\scriptsize
\setlength{\tabcolsep}{2.2pt}
\resizebox{\columnwidth}{!}{%
\begin{tabular}{lrl}
\toprule
\textbf{Dataset} & \textbf{Utterances (Bona fide / Spoofed)} & \textbf{Role} \\
\midrule
ASVspoof 2019 LA train & 25,380 (2.6k / 22.8k) & Training (existing spoofing dataset) \\
4-corpus reference ($\mathcal{R}$) & 11,809 (11.8k / ---) & Whitening (all 11,809) \\
\emph{Usable ref.\ + copies} & \emph{35,313 (11.8k / 23.5k)} & \emph{Axis estimation and training} \\
\midrule
19LA / ASV5 / ADD22 dev & 14.4k / 10.0k / 14.0k & Development set $\ddev$ \\
\midrule
19LA eval & 31,489 (4.3k / 27.2k) & Eval (A07--A19) \\
21LA & 55,567 (9.9k / 45.7k) & Eval (all 3 subsets) \\
21DF (50k) & 23,268 (0.9k / 22.4k) & Eval (stratified) \\
21DF progress & 18,754 (3.5k / 15.2k) & Eval (disjoint from DF 50k) \\
ASVspoof 5 (50k) & 49,864 (10.2k / 39.7k) & Eval (stratified) \\
\midrule
MLAAD & 72,000 (36.0k / 36.0k) & \oodseven; 8 languages \\
ADD 2023 Round 1 & 50,000 (32.4k / 17.6k) & \oodseven; Chinese \\
ADD 2022 Track 1 & 50,000 (15.3k / 34.7k) & \oodseven; noisy Chinese \\
ADD 2023 Round 2 & 50,000 (34.3k / 15.7k) & \oodseven; Chinese \\
CodecFake-A & 5,211 (2.8k / 2.4k) & \oodseven; A1/A2 TTS \\
WaveFake & 4,000 (0.5k / 3.5k) & \oodseven; neural vocoders \\
In-the-Wild (ITW) & 17,568 (9.9k / 7.6k) & \oodseven{} (full: 31.8k) \\
\bottomrule
\end{tabular}%
}
\par\vspace{2pt}\noindent\parbox{\columnwidth}{\scriptsize \textit{Notes}: Unless otherwise specified, we retain only utterances of at least 3\,s for development and evaluation. The ASVspoof 5 development subset includes 45 shorter utterances. For 21DF and ASVspoof 5, ``50k'' denotes stratified random samples of 49,998 and 50,000 trials drawn before duration filtering; 23,268 and 49,864 trials remain after it. Strata are defined by codec, source, and label for 21DF and by codec configuration and label for ASVspoof 5, with a fixed random seed. $\mathcal{R}$ comprises 1,594 19LA train, 4,000 VoxCeleb2 dev, 4,800 M-AILABS (8 languages), and 1,415 ADD 2022 train bona fide utterances; 38 VoxCeleb2 utterances whose vocoded copies failed a waveform-alignment check (zero-lag envelope correlation $< 0.8$ for either vocoder, mostly due to DC offset or strong sub-80\,Hz energy in the original) are excluded from axis estimation and training.}
\end{table}

This section outlines the evaluation benchmarks, copy-synthesis configuration, cross-partition overlap audit, and performance metrics used throughout our experiments. Table~\ref{tab:datasets} summarizes the 12 evaluation benchmarks: five ASVspoof sets~\cite{wang2020asvspoof2019,liu2023asvspoof2021,wang2026asvspoof5} and seven out-of-domain corpora (\oodseven: MLAAD~\cite{muller2024mlaad}, ADD23 R1, ADD22 T1~\cite{yi2022add}, ADD23 R2~\cite{yi2023add}, CodecFake-A~\cite{xie2024codecfake}, WaveFake~\cite{frank2021wavefake}, and In-the-Wild~\cite{muller2022itw} $\ge 3$\,s). The \oodseven{} EER is the unweighted mean of the seven test-set EERs. For ASVspoof 2021 LA, we pool all trials of at least 3\,s from the progress, evaluation, and hidden subsets (55,567 utterances), so these figures are not directly comparable to eval-only results. For CodecFake-A, we evaluate bona fide speech against speech generated by the A1 and A2 neural codec text-to-speech (TTS) systems. We evaluate the C1--C7 resynthesis conditions separately, treating the resynthesized signals as spoofed speech under the CodecFake labeling convention (Table~\ref{tab:codecfake_c}). As an external test, we also evaluate on Fake Speech Wild (FSW)~\cite{xie2025fsw}, comprising 108,203 Chinese social media utterances with undisclosed generators.

\textit{Vocoded copies.} We use two publicly available vocoders without further training, namely the 16\,kHz LibriTTS~\cite{zen2019libritts} HiFi-GAN~\cite{kong2020hifigan} from SpeechBrain~\cite{ravanelli2021speechbrain}\footnote{\url{https://huggingface.co/speechbrain/tts-hifigan-libritts-16kHz}} and the SpeechT5~\cite{ao2022speecht5} HiFi-GAN vocoder\footnote{\url{https://huggingface.co/microsoft/speecht5_hifigan}}. For each vocoder, we compute an 80-band log-mel spectrogram using a 1,024-sample window and a 256-sample frame shift. We use natural logarithms and a frequency range of 0--8\,kHz for HiFi-GAN, and base-10 logarithms and a range of 80--7,600\,Hz for SpeechT5 HiFi-GAN. Both vocoders synthesize speech at 16\,kHz. For the cross-family test in Section~\ref{sec:discussion}, we use the released LibriTTS FastDiff~\cite{huang2022fastdiff} checkpoint\footnote{\url{https://github.com/Rongjiehuang/FastDiff}} with six reverse steps and resample its 22.05\,kHz output to 16\,kHz.

We checked for shared recordings and speakers across the data partitions. No evaluation waveform matched any training or reference waveform. Matching speaker and book metadata finds no shared speaker or book between our M-AILABS reference utterances and MLAAD bona fide speech. For 6,685 spoofed MLAAD utterances, the voice prompts came from speakers also present in the M-AILABS reference set. We therefore report a separate result for MLAAD with M-AILABS excluded from the reference data and classifier training (Table~\ref{tab:overlap}). Excluding the two speakers shared by VoxCeleb2 and ITW changes the ITW EER by at most 0.013 percentage points (Table~\ref{tab:overlap}).

We orient all detection scores so that higher values indicate stronger evidence of spoofing. The equal error rate (EER) is the error rate at which the bona fide rejection rate equals the spoof acceptance rate. We also report the minimum values of the detection cost function (minDCF) and the tandem detection cost function (min t-DCF)~\cite{kinnunen2020tdcf} over all decision thresholds; before running the official ASVspoof 2019 and 2021 t-DCF scripts, which expect higher scores for bona fide speech, we negate the scores. We account for tied scores when computing EERs, obtain 95\% confidence intervals (CIs) from 2,000 paired bootstrap resamples stratified by class, and report the mean and sample SD across three random seeds for multi-seed systems. For leave-one-corpus-out (LOO) evaluation, we exclude M-AILABS for MLAAD, ADD 2022 for the three ADD test sets, and VoxCeleb2 for ITW. Each exclusion applies to whitening, axis estimation, and classifier training. We also report results on the full ITW corpus and on evaluation lists that retain utterances shorter than 3\,s. For the systems we train, we select hyperparameters and checkpoints on $\ddev$ (AASIST and fine-tuned linear controls train up to 100 epochs with patience 10). Using only the 19LA development set for model selection yields a mean \oodseven{} EER of $7.62 \pm 0.10\%$. Adding ASVspoof 5 development data yields $7.54 \pm 0.17\%$ (Table~\ref{tab:selection}). Neither result indicates an advantage from including ADD 2022 development data. On the ASVspoof 5 subset, \vocaxis{} attains the lowest minDCF (0.362 vs.\ 0.373--0.944 for all other systems), and on the official 21LA hidden subset, the two frozen whitened heads (min t-DCF 0.492 and 0.507) are comparable to the best detector retrained on our data (0.489) and below all released systems (0.522--0.985; Table~\ref{tab:dcf}).

\section{Main Results}\label{sec:results}

\begin{table*}[t]
\centering
\caption{Detection Performance of Linear Classifiers and Training-Free Scores Using XLS-R 300M and WavLM-Large (EER in \%)}
\label{tab:main_linear}
\scriptsize
\setlength{\tabcolsep}{2.4pt}
\resizebox{\textwidth}{!}{%
\begin{tabular}{lllrr rrrrr rrrrrrr rr}
\toprule
 & & & & & \multicolumn{5}{c}{\textbf{ASVspoof}} & \multicolumn{7}{c}{\textbf{Out-of-Domain}} & \multicolumn{2}{c}{\textbf{Summary}} \\
\cmidrule(lr){6-10} \cmidrule(lr){11-17} \cmidrule(lr){18-19}
\textbf{Method} & \textbf{Enc.} & \textbf{Training data} & \textbf{Params} & \textbf{$\boldsymbol{\ddev}$} & \textbf{19LA} & \textbf{21LA} & \textbf{21DF} & \textbf{DF pr.} & \textbf{ASV5} & \textbf{MLAAD} & \textbf{A23R1} & \textbf{A22T1} & \textbf{A23R2} & \textbf{CF-A} & \textbf{WF} & \textbf{ITW} & \textbf{OOD-7} & \textbf{LOO} \\
\midrule
\multicolumn{19}{l}{\textit{XLS-R 300M}} \\
Training-free axis score & Frozen & Ref only & 0 & 0.76 & 2.02 & 5.48 & 1.40 & 4.60 & 13.36 & 23.32 & 9.80 & 25.79 & 12.68 & \underline{0.36} & \underline{0.40} & 1.13 & 10.50 & 12.35 \\
Attack-centroid direction & Frozen & 19LA & 0 & 0.37 & 0.72 & 10.28 & 1.16 & 4.69 & 13.66 & 19.58 & 9.10 & 28.57 & 11.84 & 2.30 & 7.89 & \textbf{0.73} & 11.43 & 13.64 \\
Linear probe~\cite{pascu2024towards} & Frozen & 19LA & 1,025 & 3.43 & 3.51 & 10.56 & 4.76 & 4.66 & 14.91 & 35.82 & 30.84 & 28.63 & 27.99 & 3.74 & 15.60 & 21.02 & 23.38 & 23.38 \\
\vocaxislr{} & Frozen & 19LA+Ref & 24,577 & \underline{0.07} & \textbf{0.23} & 3.59 & \textbf{0.61} & 1.35 & \underline{13.15} & \underline{16.26} & \underline{7.66} & \underline{25.35} & \underline{10.41} & \textbf{0.18} & \textbf{0.09} & \underline{1.10} & \underline{8.72} & \underline{9.93} \\
\oursrow \textbf{\vocaxis{} (ours)} & Frozen & 19LA+Ref & 24,601 & \textbf{0.06} & \underline{0.36} & 3.19 & \underline{0.65} & \underline{1.16} & \textbf{12.53} & \textbf{13.81} & \textbf{5.89} & \textbf{24.33} & \textbf{7.60} & 1.12 & 1.41 & 1.50 & \textbf{7.95} & \textbf{8.96} \\
XLS-R + linear & FT & 19LA & 315.4M & 0.97 & 0.92 & \underline{3.00} & 3.41 & 2.08 & 14.30 & 39.46 & 25.43 & 26.39 & 26.88 & 0.40 & 17.05 & 5.78 & 20.20 & 20.20 \\
XLS-R + linear & FT & 19LA+Ref & 315.4M & \textbf{0.06} & 1.63 & \textbf{2.00} & 1.18 & \textbf{1.11} & 16.02 & 41.14 & 23.21 & 44.95 & 20.21 & 0.77 & 54.68 & 12.55 & 28.21 & -- \\
\midrule
\multicolumn{19}{l}{\textit{WavLM-Large}} \\
Training-free axis score & Frozen & Ref only & 0 & 3.26 & 8.80 & 16.88 & 4.72 & 11.71 & 16.30 & 32.43 & 15.83 & 34.97 & 17.10 & 0.76 & \underline{0.63} & \underline{3.61} & 15.05 & 16.62 \\
Linear probe~\cite{pascu2024towards} & Frozen & 19LA & 1,025 & 16.84 & 1.99 & 12.63 & 5.37 & 4.24 & 23.17 & 46.83 & 36.03 & 46.16 & 36.91 & 1.44 & 12.20 & 15.24 & 27.83 & 27.83 \\
\vocaxislr{} & Frozen & 19LA+Ref & 12,289 & \textbf{0.29} & \textbf{1.49} & \underline{5.69} & \textbf{0.82} & \textbf{2.49} & \underline{14.71} & \textbf{16.69} & \underline{10.34} & \underline{30.82} & \underline{13.16} & \underline{0.61} & \textbf{0.40} & \textbf{2.65} & \underline{10.67} & \underline{12.39} \\
\oursrow \textbf{\vocaxis{} (ours)} & Frozen & 19LA+Ref & 12,301 & \underline{0.56} & \underline{1.75} & \textbf{4.24} & \underline{1.12} & \underline{2.60} & \textbf{12.68} & \underline{17.74} & \textbf{9.71} & \textbf{29.75} & \textbf{11.77} & \textbf{0.45} & 1.06 & 3.82 & \textbf{10.62} & \textbf{12.25} \\
\bottomrule
\end{tabular}%
}
\par\vspace{2pt}\noindent\parbox{\textwidth}{\scriptsize \textit{Notes}: Bold: lowest per column within each backbone group; underline: second lowest. \texttt{Ref}: four-corpus reference speech plus vocoded copies. Both \vocaxis{} and \vocaxislr{} use RawBoost unless otherwise stated. The development set determines the layers and the regularization parameter for each classifier. \vocaxis{} uses all 24 layers with $\lambda=0$ for XLS-R 300M and the lower 12 layers for WavLM-Large. For systems trained with three random seeds, entries are means over the three runs (\oodseven{} SD: \vocaxis{} 0.24 on XLS-R and 0.28 on WavLM-Large, LOO SD 0.35 on WavLM-Large; FT XLS-R + linear 0.14 on 19LA and 1.19 on 19LA + Ref). We fit \vocaxislr{} once, using a deterministic initialization. For the attack-centroid score, we replace $\vect{q}_\ell$ in~(4) with the normalized difference between the mean whitened representations of spoofed and bona fide utterances in the 19LA training set. LOO `--': not retrained under LOO.}
\end{table*}

\begin{table*}[t]
\centering
\caption{Comparison of \vocaxis{} with Released Countermeasures and Systems Trained in This Study on 12 Evaluation Sets (EER in \%)}
\label{tab:compare}
\scriptsize
\setlength{\tabcolsep}{2.3pt}
\resizebox{\textwidth}{!}{%
\begin{tabular}{llr rrrrr rrrrrrr rr}
\toprule
 & & & \multicolumn{5}{c}{\textbf{ASVspoof}} & \multicolumn{7}{c}{\textbf{Out-of-Domain}} & \multicolumn{2}{c}{\textbf{Summary}} \\
\cmidrule(lr){4-8} \cmidrule(lr){9-15} \cmidrule(lr){16-17}
\textbf{System} & \textbf{Enc.} & \textbf{Params} & \textbf{19LA} & \textbf{21LA} & \textbf{21DF} & \textbf{DF pr.} & \textbf{ASV5} & \textbf{MLAAD} & \textbf{A23R1} & \textbf{A22T1} & \textbf{A23R2} & \textbf{CF-A} & \textbf{WF} & \textbf{ITW} & \textbf{OOD-7} & \textbf{ITW All} \\
\midrule
\multicolumn{17}{l}{\textit{Systems trained on 19LA (last row trained in this study)}} \\
AASIST~\cite{jung2022aasist} & --- & 297.9k & 0.92 & 12.39 & 17.52 & 7.99 & 35.89 & 26.61 & 49.58 & 44.94 & 32.00 & 9.83 & 46.20 & 42.43 & 35.94 & 43.00 \\
AASIST-L~\cite{jung2022aasist} & --- & 85.3k & 0.99 & 13.36 & 15.81 & 8.68 & 37.58 & 32.26 & 44.22 & 42.53 & 33.37 & 13.71 & 41.80 & 44.47 & 36.05 & 44.47 \\
W2V2-AASIST~\cite{tak2022wav2vec} & FT & 317.8M & \underline{0.18} & \underline{1.21} & 5.13 & 0.99 & 16.48 & 20.43 & 23.78 & 27.37 & 21.13 & 0.18 & 23.63 & 9.30 & 17.97 & 11.20 \\
XLSR-SLS~\cite{zhang2024sls} & FT & 340.8M & 0.21 & 3.15 & 1.24 & 1.50 & 19.15 & 26.56 & 18.84 & 30.50 & 19.33 & 0.32 & 4.54 & 4.73 & 14.98 & 7.46 \\
DPDA-GA-AASIST~\cite{truong2026dpda} & FT & 317.8M & \textbf{0.15} & 1.40 & 1.40 & \textbf{0.64} & 18.87 & \underline{17.05} & 19.88 & 27.80 & \underline{18.65} & \underline{0.08} & 6.14 & 3.93 & \underline{13.36} & 5.42 \\
XLSR-Conformer-TCM~\cite{truong2024tcm} & FT & 319.8M & \underline{0.18} & 2.81 & \underline{0.93} & 0.93 & 19.16 & 26.46 & 22.80 & 32.95 & 21.52 & 0.12 & 4.66 & 4.68 & 16.17 & 7.85 \\
XLSR-Mamba~\cite{xiao2024xlsrmamba} & FT & 319.3M & 0.42 & \textbf{1.02} & 2.40 & \underline{0.87} & 14.72 & 22.54 & 22.30 & 31.73 & 26.17 & 0.16 & 10.31 & 4.31 & 16.79 & 6.65 \\
XLS-R + AASIST (our training) & FT & 315.9M & 0.62 & 2.15 & 3.41 & 0.92 & 15.35 & 25.61 & 22.39 & \underline{25.41} & 22.18 & 0.40 & 13.59 & 6.08 & 16.52 & 11.51 \\
\midrule
\multicolumn{17}{l}{\textit{Systems trained on 19LA + Ref}} \\
XLS-R + AASIST & FT & 315.9M & 1.19 & 2.87 & 1.29 & 1.54 & 14.93 & 24.21 & 18.77 & 34.77 & 21.49 & 0.64 & 4.83 & 2.47 & 15.31 & 6.00 \\
DPDA-GA-AASIST & FT & 317.8M & 2.09 & 3.46 & 1.17 & 2.48 & 14.32 & 28.88 & 16.76 & 29.53 & 21.71 & 0.19 & 6.85 & 2.01 & 15.13 & \underline{4.50} \\
XLSR-SLS & FT & 340.8M & 1.01 & 4.54 & 1.16 & 2.35 & 15.42 & 22.77 & \underline{15.60} & 30.43 & 20.23 & \textbf{0.07} & 7.05 & \underline{1.78} & 13.99 & \textbf{3.83} \\
XLS-R + AASIST (unwhitened) & Frozen & 447.3k & 2.04 & 8.24 & 1.42 & 2.79 & 16.66 & 27.97 & 16.42 & 30.57 & 20.02 & 0.71 & \underline{1.69} & 2.95 & 14.33 & 6.26 \\
XLS-R + AASIST (whitened) & Frozen & 447.3k & 2.26 & 6.60 & 1.46 & 3.88 & \underline{12.96} & 23.53 & 15.82 & 29.94 & 18.83 & 1.17 & 2.81 & 2.72 & 13.55 & 6.19 \\
\midrule
\oursrow \textbf{\vocaxis{} (ours)} & Frozen & 24.6k & 0.36 & 3.19 & \textbf{0.65} & 1.16 & \textbf{12.53} & \textbf{13.81} & \textbf{5.89} & \textbf{24.33} & \textbf{7.60} & 1.12 & \textbf{1.41} & \textbf{1.50} & \textbf{7.95} & 5.12 \\
\bottomrule
\end{tabular}%
}
\par\vspace{2pt}\noindent\parbox{\textwidth}{\scriptsize \textit{Notes}: Bold: lowest per column; underline: second lowest. Multi-seed rows report three-seed means (\oodseven{} SD: FT XLS-R + AASIST [19LA] 1.71, FT XLS-R + AASIST [19LA + Ref] 0.52, XLSR-SLS 1.47, DPDA-GA-AASIST 1.76, frozen unwhitened XLS-R + AASIST 0.68, frozen whitened XLS-R + AASIST 2.30, \vocaxis{} 0.24). Differences in mean \oodseven{} EER (\vocaxis{} minus baseline) and paired bootstrap 95\% CIs are $-5.41$ $[-5.62, -5.24]$~percentage points (pp) vs.\ released DPDA-GA-AASIST and $-8.57$ $[-8.80, -8.35]$~pp vs.\ 19LA FT XLS-R + AASIST. Released systems score their first 64,600/66,800 samples; \vocaxis{} averages up to four 3\,s windows (single 4\,s crop: 8.25\% \oodseven).}
\end{table*}

In this section, we evaluate \vocaxis{} and the training-free axis score across 12 benchmarks and compare them with existing countermeasures. After summarizing overall linear-head and distance-based baselines, Section~\ref{sec:released} compares \vocaxis{} against released 19LA-trained systems, Section~\ref{sec:samedata} evaluates detectors retrained on identical data, Section~\ref{sec:fsw} conducts external validation on social media speech, and Section~\ref{sec:wavlm} examines transfer to WavLM-Large.

On \oodseven{}, \vocaxis{} achieves a mean EER of \textbf{7.95 $\pm$ 0.24\%}, compared with 16.52\% for our fine-tuned XLS-R + AASIST baseline (Tables~\ref{tab:main_linear} and~\ref{tab:compare}). The mean EER under LOO evaluation is \textbf{8.96\%}. The linear back end has 24,601 trainable parameters, approximately 0.008\% of the number updated during fine-tuning (Fig.~\ref{fig:params}). The largest reductions in EER occur on MLAAD, ADD23 R1 and R2, WaveFake, and ITW. The two systems perform similarly on ADD22 T1. On CodecFake-A, the EERs are 1.12\% for \vocaxis{}, 0.40\% for the fine-tuned baseline, and 0.18\% for \vocaxislr{}. Without classifier training, the mean EER is 10.50\% on \oodseven{} and 12.35\% under LOO evaluation. The \oodseven{} EER is lower than those of all seven released systems. The paired 95\% CI for the difference relative to the best released system is $[-3.07, -2.68]$ percentage points (pp). \vocaxis{} yields lower EERs than the fine-tuned baseline on 19LA, the 21DF subset, and ASVspoof 5, but higher EERs on 21LA (3.19\% vs.\ 2.15\%) and the 21DF progress subset (1.16\% vs.\ 0.92\%). Section~\ref{sec:analysis}-C examines the effect of the transmission channel.

We next assess whether isotropic distance from the bona fide mean is sufficient for detection. Following~\cite{niekurzak2026mln}, averaging the squared norm of the whitened representation across layers yields near-chance mean EERs of 49.79\% with four-corpus whitening and 50.55\% with 19LA-only whitening (Table~\ref{tab:diag}). By contrast, averaging unsigned projection norms onto the subspaces spanned by the top three shift eigenvectors (dimension selected on $\ddev$; Table~\ref{tab:selection}) lowers the mean EER to 17.81\%, yet still trails our signed axis score (10.50\%), suggesting that the sign of the axial shift carries information beyond its magnitude. Replacing $\vect{q}_\ell$ with the normalized 19LA spoof-minus-bona-fide mean (using spoof labels; Table~\ref{tab:main_linear}) yields 11.43\% \oodseven{}, close to the label-free vocoder axis (10.50\%, layer-mean $|\cos| = 0.38$) and slightly stronger on in-the-wild speech (ITW 0.73\% vs.\ 1.13\%; all FSW 20.41\% vs.\ 25.98\%). In our whitened feature space, the centroid direction estimated from labeled 19LA data~\cite{patil2026frozen} also discriminates between bona fide and spoofed speech across corpora.

\subsection{Released 19LA-Trained Systems}\label{sec:released}
\begin{figure}[t]
    \centering
    \includegraphics[width=\columnwidth]{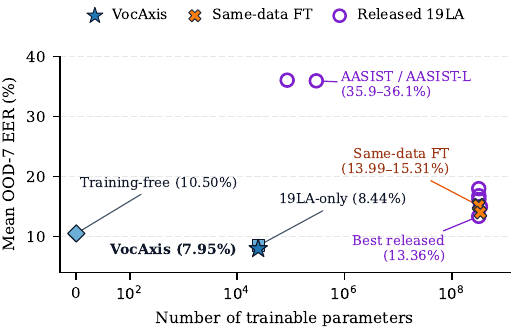}
    \caption{Mean \oodseven{} EER versus the number of trainable parameters for \vocaxis{} variants (blue), systems fine-tuned on 19LA + Ref (orange), and seven released systems trained on 19LA (open purple markers). Positive parameter counts are shown on a logarithmic scale. The separate marker at zero denotes the training-free score.}
    \label{fig:params}
\end{figure}

Evaluated against seven released 19LA-trained systems on identical trial lists (Table~\ref{tab:compare} and Fig.~\ref{fig:params}), \vocaxis{} achieves the lowest mean \oodseven{} EER (7.95\% vs.\ 13.36\%--36.05\%) and ranks first on six of the seven individual test sets. Each released system uses its original input length of 64,600 or 66,800 samples and reproduces its published 19LA or 21LA EER to two decimal places (Table~\ref{tab:released_repro}). This margin does not stem from ADD reference data or multi-window inference: excluding ADD reference speech and its vocoded copies when evaluating the three ADD test sets still yields 8.22\% \oodseven{}; on the four non-ADD sets, \vocaxis{} averages 4.46\% vs.\ 6.80\% for the best released system (5.76\% LOO; Table~\ref{tab:diag}); and scoring only the first 4\,s of each utterance gives a mean \oodseven{} EER of $8.25 \pm 0.47\%$ for \vocaxis{} and 8.51\% for \vocaxislr{} (Section~\ref{app:fullduration}). \vocaxis{} also outperforms the best released system on the full ITW set (5.12\% vs.\ 5.42\%), the ASVspoof 5 subset (12.53\% vs.\ 14.72\%), the 21DF subset (0.65\% vs.\ 0.93\%), and full-duration \oodseven{} (10.17\% vs.\ 14.61\%). On full-duration \oodseven{}, even the training-free score (13.45\%) yields a lower mean EER than any released system evaluated here.

Although released fine-tuned encoders retain an edge on ASVspoof datasets, CodecFake-A, and repeat-padded short utterances (19LA: 0.15\% vs.\ 0.36\%; 21LA: 1.02\% vs.\ 3.19\%; DF progress: 0.64\% vs.\ 1.16\%; CodecFake-A: 0.08\% vs.\ 1.12\%; ITW utterances under 3\,s: 7.41\% for DPDA-GA-AASIST vs.\ 9.47\%; Table~\ref{tab:itw}), this advantage reverses once nonspeech frames are removed on the 21LA hidden subset. Under that protocol, \vocaxis{} achieves the lowest mean EER among all evaluated systems (9.60\%, compared with 9.93\%--12.76\% for systems retrained on 19LA + Ref), and its EER rises by a factor of 2.3 relative to the evaluation subset (from 4.14\% to 9.60\%), compared with 3.9--18.5 for the released fine-tuned systems. On the full 21DF evaluation subset, \vocaxis{} likewise achieves the lowest EER of all systems, including the five retrained on 19LA + Ref (1.60\% vs.\ 1.95\%--3.60\%; Table~\ref{tab:official}). Meanwhile, the waveform-based AASIST and AASIST-L systems achieve sub-1\% EERs on 19LA yet exceed 35\% mean EER on \oodseven{}.

\subsection{Comparison of Detectors Trained on the Same Data}\label{sec:samedata}
Retraining three fine-tuned detectors on the exact same 19LA + Ref training set (using each detector's training recipe and selecting checkpoints on $\ddev$; Tables~\ref{tab:compare} and~\ref{tab:samedata}) does not close the generalization gap. For XLS-R + AASIST, the mean \oodseven{} EER decreases only modestly from 16.52\% with 19LA alone to 15.31\% with 19LA + Ref, while retrained XLSR-SLS and DPDA-GA-AASIST yield 13.99\% and 15.13\%, respectively (vs.\ 14.98\% and 13.36\% for their released checkpoints). \vocaxis{} remains 6.0--7.4~pp lower than all three fine-tuned systems (all paired 95\% CIs exclude zero) and exhibits markedly lower run-to-run variability (SD 0.24~pp vs.\ 0.52, 1.47, and 1.76~pp for XLS-R + AASIST, XLSR-SLS, and DPDA-GA-AASIST, respectively).

\vocaxis{} also outperforms the three fine-tuned systems under the full-duration, short-utterance, OOD-8, and neural-codec protocols in Table~\ref{tab:samedata}: it reaches 10.17\% vs.\ 15.29--16.48\% on full-duration \oodseven{} (14.18\% vs.\ 18.12--19.65\% on $<3$\,s utterances; Table~\ref{tab:fulldur_sys}), 8.55\% vs.\ 14.24--15.49\% on OOD-8, and 5.35\% vs.\ 11.07--27.52\% on CodecFake C1--C7. A different picture emerges when all utterances in ITW and FSW are included: on full ITW, XLSR-SLS (3.83\%) and DPDA-GA-AASIST (4.50\%) slightly outperform \vocaxis{} (5.12\%; XLS-R + AASIST: 6.00\%), and on all FSW utterances only XLS-R + AASIST (17.27\%) achieves a lower EER than \vocaxis{} (18.18\%; others: 19.94\% and 21.98\%; Table~\ref{tab:fsw}). Notably, however, \vocaxislr{} uses the exact same frozen, whitened features yet achieves the lowest EER on both ITW (3.30\%) and FSW (16.38\%), indicating that the classifier, rather than the features, contributes to this gap. Averaging the two standardized scores with equal weights selected on $\ddev$ lowers EER to 3.96\% on ITW and 16.75\% on FSW while keeping mean \oodseven{} virtually unchanged at 7.94\% (Section~\ref{app:fusion}).

With the XLS-R encoder frozen, whitening reduces the mean \oodseven{} EER of AASIST only modestly from $14.33 \pm 0.68\%$ to $13.55 \pm 2.30\%$ (difference $-0.78$~pp, paired 95\% CI $[-0.87, -0.67]$~pp) while increasing run-to-run variance, whereas replacing AASIST with \vocaxis{} on the same whitened features drops the EER to 7.95\%. Conversely, jointly fine-tuning XLS-R with a plain linear classifier reaches 0.06\% on $\ddev$ yet collapses to $28.21 \pm 1.19\%$ on \oodseven{} (54.68\% on WaveFake). Additional training audio alone therefore does not explain the performance of \vocaxis{}; indeed, when reference utterances and their vocoded copies are used only for offline estimation, the regularized classifier trained on 19LA alone still achieves 8.44\% (Section~\ref{sec:ablation}-A).

Retraining fine-tuned XLS-R + AASIST on 19LA + Ref also raises the bona fide rejection rate on 21LA relative to 19LA alone (from 5.25\% to 8.03\% for GSM and from 4.91\% to 5.41\% for PSTN transmission; Table~\ref{tab:channel}), consistent with heightened sensitivity to channel distortions (Section~\ref{sec:analysis}-C).

\begin{table}[t]
\centering
\caption{EERs (\%) Across Evaluation Protocols for Systems Trained on 19LA + Ref}
\label{tab:samedata}
\scriptsize
\setlength{\tabcolsep}{1.7pt}
\begin{tabular}{lrrrrrrrr}
\toprule
 & & & \multicolumn{2}{c}{\textbf{Full-dur.}} & \multicolumn{2}{c}{\textbf{FSW}} & & \textbf{CF} \\
\cmidrule(lr){4-5} \cmidrule(lr){6-7}
\textbf{System} & \textbf{OOD-7} & \textbf{$\boldsymbol{\Delta}$} & \textbf{Full} & \textbf{$\boldsymbol{<}$3\,s} & \textbf{All} & \textbf{$\boldsymbol{\ge}$3\,s} & \textbf{OOD-8} & \textbf{C1--7} \\
\midrule
XLS-R + AASIST & 15.31 $\pm$ 0.52 & $+7.36$ & 16.48 & 19.65 & \underline{17.27} & 13.25 & 15.05 & 27.52 \\
DPDA-GA-AASIST & 15.13 $\pm$ 1.76 & $+7.19$ & 16.26 & 18.45 & 21.98 & 18.02 & 15.49 & 15.34 \\
XLSR-SLS & 13.99 $\pm$ 1.47 & $+6.04$ & 15.29 & 18.12 & 19.94 & 15.95 & 14.24 & 11.07 \\
\midrule
\vocaxislr{} & \underline{8.72} & $+0.77$ & \underline{10.25} & \textbf{12.50} & \textbf{16.38} & \textbf{11.95} & \underline{9.12} & \textbf{3.61} \\
\oursrow \textbf{\vocaxis{}} & \textbf{7.95 $\pm$ 0.24} & --- & \textbf{10.17} & \underline{14.18} & 18.18 & \underline{12.77} & \textbf{8.55} & \underline{5.35} \\
\bottomrule
\end{tabular}
\par\vspace{2pt}\noindent\parbox{\columnwidth}{\scriptsize \textit{Notes}: Top three rows: fine-tuned; bottom two: frozen. Bold: lowest; underline: second lowest. $\Delta$: system minus \vocaxis{} \oodseven{} (all paired bootstrap 95\% CIs exclude zero). Full-dur.\ restores $<3$\,s utterances. The OOD-8 EER is the arithmetic mean of the seven individual \oodseven{} EERs and the EER on FSW utterances lasting at least 3\,s. CF C1--7: CodecFake resynthesis subsets. $\pm$: SD over three seeds (\oodseven{} only). We fit \vocaxislr{} once, using a deterministic initialization.}
\end{table}

\subsection{External Validation on Social Media Speech}\label{sec:fsw}
Whereas all seven released systems exceed 34\% EER on the full FSW corpus of Chinese social media speech~\cite{xie2025fsw}, our frozen whitened classifiers remain markedly more robust: \vocaxis{} achieves $18.18 \pm 1.43\%$ (12.77\% on $\ge 3$\,s utterances), \vocaxislr{} reaches 16.38\%, and even the training-free score attains 25.98\% (Table~\ref{tab:fsw}). Retrained on 19LA + Ref, DPDA-GA-AASIST and XLSR-SLS reach 21.98\% and 19.94\% on the full corpus (18.02\% and 15.95\% on $\ge 3$\,s; 29.79\% and 27.08\% on $<3$\,s utterances), both trailing \vocaxis{}. This gain does not rely on Chinese reference speech: excluding ADD reference utterances and their vocoded copies leaves the full-FSW EER virtually unchanged ($17.83 \pm 0.75\%$), whereas excluding VoxCeleb2 raises it to 25.43\% (still well below every released system).

\subsection{Evaluation with WavLM-Large}\label{sec:wavlm}
The same whitened-axis pipeline transfers directly to a second SSL encoder, WavLM-Large (Table~\ref{tab:main_linear}). Model selection on $\ddev$ retains the lower 12 layers (12,301 trainable parameters), yielding a mean \oodseven{} EER of \textbf{10.62 $\pm$ 0.28\%} for \vocaxis{} and 10.67\% for \vocaxislr{}, outperforming the WavLM-Large training-free score (15.05\%), the final-layer probe (27.83\%), and both fine-tuned XLS-R + AASIST baselines (16.52\% and 15.31\%). With $\lambda$ selected separately for each configuration, RawBoost cuts the 21LA EER from 12.31\% to 4.24\% and reduces mean \oodseven{} from 11.66\% to 10.62\% (Table~\ref{tab:diag}). Under LOO evaluation, the mean EERs are $12.25 \pm 0.35\%$ for \vocaxis{}, 12.39\% for \vocaxislr{}, and 16.62\% for the training-free score. Because XLS-R 300M achieves the lower mean \oodseven{} EER (7.95\%), we use it in the following analyses.

\section{Analysis of the Vocoder Axis and Channel Effects}\label{sec:analysis}
This section investigates the geometric mechanism behind \vocaxis{} and its behavior under channel distortion. Specifically, we examine the eigenvalue spectrum of paired vocoder shifts (Section~\ref{sec:analysis}-A), the cross-corpus alignment of the vocoder axes with empirical class-centroid differences (Section~\ref{sec:analysis}-B), the displacement of bona fide speech caused by telephony and lossy codecs (Section~\ref{sec:analysis}-C), and the mitigating effect of RawBoost augmentation (Section~\ref{sec:analysis}-D).

\subsection{The Vocoder Axis in Whitened Frozen Features}
\begin{figure*}[t]
    \centering
    \includegraphics[width=0.72\textwidth]{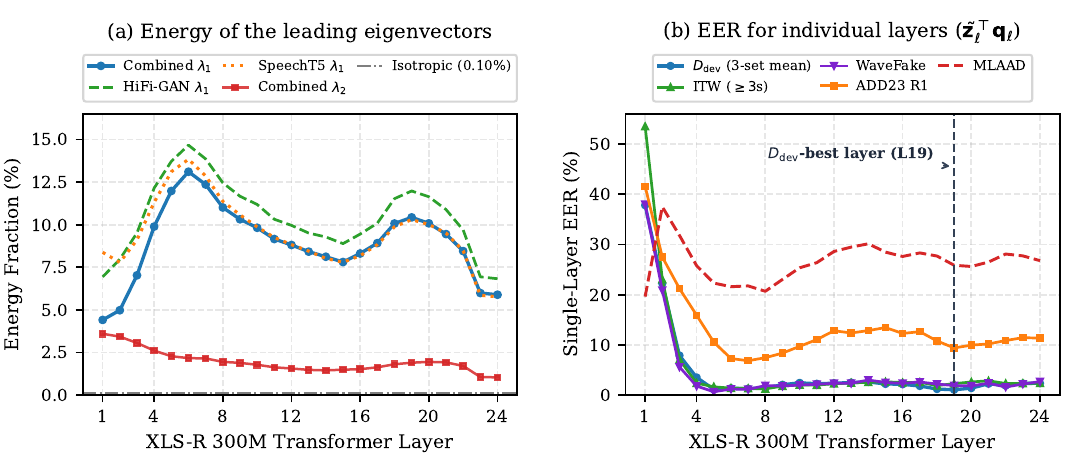}
    \caption{Panel~(a) shows the energy fraction captured by the leading eigenvector of the paired differences at each XLS-R 300M layer, together with the second eigenvector and the isotropic baseline of $1/1{,}024$ (approximately 0.10\%). Panel~(b) shows the EER obtained using the projection $\tilde{\vect{z}}_\ell^\top\vect{q}_\ell$ at each layer separately.}
    \label{fig:spectrum}
\end{figure*}

The leading eigenvector captures a concentrated fraction of the energy of the paired differences: in every layer, it explains 4.4\%--13.1\% of the paired-shift energy (45--134 times the isotropic share of $1/1{,}024 \approx 0.1\%$; Fig.~\ref{fig:spectrum}a). Without classifier training, individual projections from layers 5--8 and 18--20 already reach EERs of 1.06\%--1.45\% on $\ddev$ (Fig.~\ref{fig:spectrum}b), and layer~19 receives the largest positive weight in all three training runs. Nevertheless, no single layer generalizes uniformly across corpora: even layer~19 ranges from 1.89\% on WaveFake to 26.40\% on ADD22 T1 (Table~\ref{tab:diag}). Consequently, unweighted averaging over all 24 layers yields 10.50\% mean \oodseven{} EER, and learning per-layer weights together with the orthogonal residual further lowers it to 7.95\%.

Crucially, whitening does not simply concentrate shift energy; it changes which direction leads. Before whitening, the leading eigenvector actually captures an even larger share of energy (21\%--33\% in layers 5, 12, 19, and 24), yet averaging its projections across layers degrades mean \oodseven{} EER to 19.99\% (vs.\ 10.50\% after whitening), with individual EERs for layers 22--24 falling to 56\%--58\% (Table~\ref{tab:diag}). Thus, a large energy fraction alone does not guarantee good class separation (Fig.~\ref{fig:scatter}).

\subsection{Alignment with Class-Centroid Differences Across Corpora}
\begin{figure*}[t]
    \centering
    \includegraphics[width=0.72\textwidth]{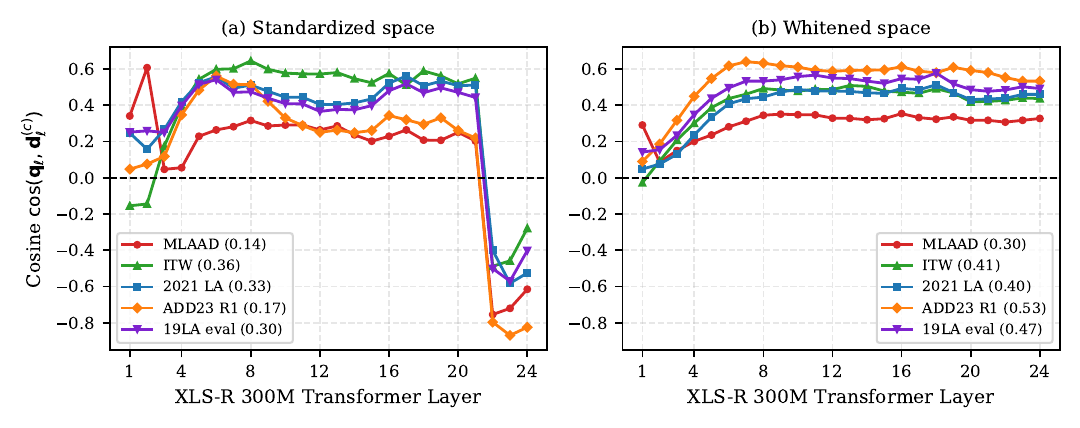}
    \caption{Cosine similarity between the vocoder axis $\vect{q}_\ell$ and the direction $\vect{d}_\ell^{(c)}$ from the bona fide centroid to the spoofed centroid of corpus $c$. We estimate both directions in~(a) the standardized space and~(b) the whitened space. Values in parentheses are means over 24 layers.}
    \label{fig:cosine}
\end{figure*}

For each test corpus $c$ and layer $\ell$, we define $\vect{d}_\ell^{(c)}$ as the unit vector pointing from the mean bona fide representation to the mean spoofed representation. We compute this vector separately in the standardized and whitened spaces and compare it with the vocoder axis estimated in the same space (Fig.~\ref{fig:cosine}). Across all five test corpora, whitening raises the 24-layer mean cosine $\cos(\vect{q}_\ell, \vect{d}_\ell^{(c)})$ (MLAAD: $0.14 \to 0.30$; ITW: $0.36 \to 0.41$; 21LA: $0.33 \to 0.40$; ADD23 R1: $0.17 \to 0.53$; 19LA eval: $0.30 \to 0.47$). It also removes the deep-layer sign inversions seen in unwhitened standardized space, where the cosines for layers 22--24 range from $-0.87$ to $-0.49$; after whitening, the lowest per-corpus cosines ($-0.03$ to $+0.14$) appear only in layers 1--2. Meanwhile, pairwise cosines between distinct test corpora do not rise (e.g., MLAAD vs.\ ITW drops from 0.27 to 0.19, and ITW vs.\ 21LA from 0.43 to 0.33; layer-mean split-half cosine $\ge 0.996$). After whitening, the cosine similarity with the vocoder axis increases on average for each corpus, even though the corpus-specific directions remain distinct. The layer-averaged similarities range from 0.30 to 0.53.

\subsection{Effects of Telephony and Compression on Bona Fide Speech}
\begin{figure*}[!t]
    \centering
    \includegraphics[width=0.70\textwidth]{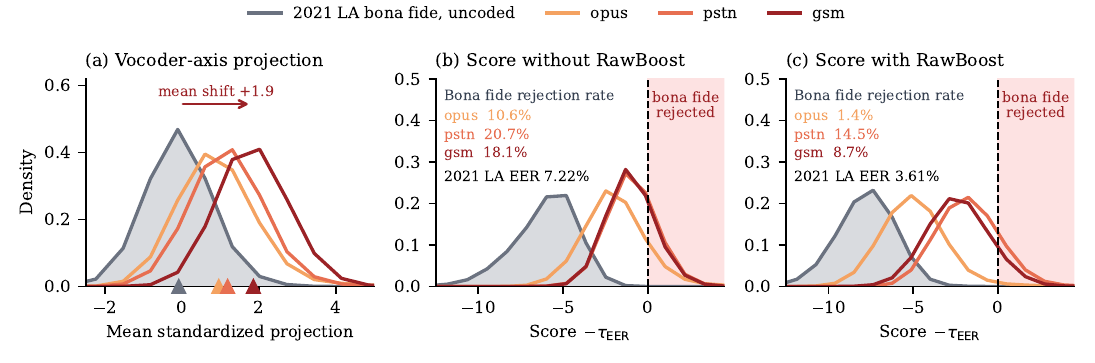}
    \caption{Distributions for bona fide ASVspoof 2021 LA trials by codec. Panel~(a) shows the mean projection over layers. Triangles mark the codec-specific means. The projections are independent of RawBoost. Panels~(b) and~(c) show the scores without and with RawBoost, respectively, for all 24 layers and $\lambda = 0.1$. We subtract the overall EER threshold for each run before pooling the scores across the three runs. The percentages are the mean bona fide rejection rates across runs (Table~\ref{tab:channel}). The curves show smoothed densities estimated with 25 bins.}
    \label{fig:channel_shift}
\end{figure*}

We investigate the higher 21LA EER of \vocaxis{} by examining bona fide trials separately for each codec. The 21LA evaluation attacks (A07--A19) are absent from the 19LA training set. For uncoded speech and speech transmitted using G.722, \vocaxis{} without RawBoost yields EERs of 0.50\% and 0.70\%, respectively, compared with 0.90\% and 1.17\% for the fine-tuned baseline. At the overall EER threshold, \vocaxis{} misclassifies at most 0.14\% of bona fide trials in either condition. Under narrowband or lossy codecs, however, bona fide speech shifts sharply in the positive direction along the fixed vocoder axis itself (Fig.~\ref{fig:channel_shift}a; Table~\ref{tab:diag}): the layer-averaged projection rises from $-0.08$ on uncoded speech (\texttt{none}) to $+0.96$ on Opus, $+1.19$ on PSTN, and $+1.86$ on GSM. Applying simulated GSM coding to 2,953 clean reference utterances directly reproduces this shift ($0.00 \to +1.71$): for the classifier trained on the lower 12 layers without RawBoost, the bona fide rejection rate rises from 0.17\% to 13.58\% (and from 0.16\% to 15.11\% with the axial term $S(x)$ alone; Table~\ref{tab:diag}).

We observe a similar increase in errors on bona fide trials in the 21DF progress subset. Without RawBoost, the 24-layer classifier with $\lambda = 0.1$ misclassifies 0.00\% of bona fide trials for both \texttt{nocodec} and \texttt{m4a}, compared with 11.53\% for \texttt{low\_mp3} and 11.19\% for \texttt{high\_mp3}. For the main \vocaxis{} configuration with RawBoost, GSM remains challenging. At the overall EER threshold, 13.56\% of bona fide GSM trials are classified as spoofed, compared with 14.83\% for XLSR-SLS and 11.23\% for XLSR-Conformer-TCM. The corresponding rates for XLSR-Mamba and W2V2-AASIST are below 4\% (Table~\ref{tab:codec_far_full}).

\begin{table}[t]
\centering
\caption{ASVspoof 2021 LA Results by Codec for Utterances of at Least 3\,s Across All Subsets (EER / Bona Fide Rejection Rate, Both in \%)}
\label{tab:channel}
\scriptsize
\setlength{\tabcolsep}{2.4pt}
\begin{tabular}{lrrrr}
\toprule
\textbf{Codec} & \textbf{FT Base} & \textbf{Same-Data FT} & \textbf{\vocaxis{} (all 24,} & \textbf{\vocaxis{} (all 24,} \\
 & & & \textbf{$\boldsymbol{\lambda\!=\!0.1}$, w/o RB)} & \textbf{$\boldsymbol{\lambda\!=\!0.1}$, +RB)} \\
\midrule
\texttt{none} & 0.90 / 0.64 & 1.10 / 0.69 & \underline{0.50} / 0.00 & \textbf{0.15} / 0.00 \\
\texttt{g722} & 1.17 / 0.64 & 1.39 / 1.09 & \underline{0.70} / 0.14 & \textbf{0.22} / 0.14 \\
\texttt{alaw} & \textbf{0.99} / 0.94 & 1.65 / 1.51 & 2.81 / 0.33 & \underline{1.19} / 0.19 \\
\texttt{ulaw} & \underline{1.14} / 1.12 & 1.42 / 1.31 & 2.77 / 0.60 & \textbf{0.87} / 0.29 \\
\texttt{opus} & \textbf{1.54} / 1.57 & 2.05 / 2.04 & 5.58 / 10.59 & \underline{1.59} / 1.45 \\
\texttt{gsm} & \textbf{0.99} / 5.25 & \underline{1.98} / 8.03 & 6.83 / 18.08 & 2.14 / 8.66 \\
\texttt{pstn} & \textbf{1.17} / 4.91 & \underline{4.32} / 5.41 & 12.18 / 20.70 & 5.06 / 14.47 \\
\midrule
\textbf{Overall} & \textbf{2.15} / 2.16 & \underline{2.87} / 2.87 & 7.22 / 7.22 & 3.61 / 3.61 \\
\bottomrule
\end{tabular}
\par\vspace{2pt}\noindent\parbox{\columnwidth}{\scriptsize \textit{Notes}: Bold: lowest EER per row; underline: second lowest. For each codec, the first value is the EER computed on trials for that codec. The second is the percentage of bona fide trials rejected at the system's EER threshold determined over all codecs. FT Base: fine-tuned XLS-R + AASIST trained on 19LA; Same-Data FT: fine-tuned XLS-R + AASIST retrained on 19LA + Ref. Each entry is the mean over three training runs. The two \vocaxis{} systems use all 24 layers and $\lambda = 0.1$ and differ only in the use of RawBoost. The main configuration ($\lambda=0$, +RB) achieves 3.19\% overall 21LA EER.}
\end{table}

\subsection{Effect of RawBoost}
RawBoost substantially reduces bona fide rejection rates without updating the encoder, although a residual offset persists under PSTN transmission. With all 24 layers and $\lambda = 0.1$ (holding the encoder, whitening transforms, and vocoder axes fixed), RawBoost~\cite{tak2022rawboost} lowers EER from 7.22\% to 3.61\% on 21LA, from 4.44\% to 0.74\% on the 21DF progress subset, and from 8.68\% to 7.50\% on \oodseven{}. Specifically, the bona fide rejection rate at the overall EER threshold drops from 10.59\% to 1.45\% for Opus and from 18.08\% to 8.66\% for GSM (Table~\ref{tab:channel}), while on the 21DF progress subset it falls from 11.53\% to 3.29\% for \texttt{low\_mp3} and from 11.19\% to 0.48\% for \texttt{high\_mp3}. On PSTN, however, although the within-codec EER falls sharply from 12.18\% to 5.06\%, the bona fide rejection rate at the global threshold declines only from 20.70\% to 14.47\%, reflecting the sensitivity of narrowband PSTN to threshold placement.

\section{Ablation Studies}\label{sec:ablation}
This section quantifies the contribution of each design choice in \vocaxis{}. Section~\ref{sec:ablation}-A presents component ablations covering whitening, scoring-head structure, training data, augmentation, and layer depth, while Section~\ref{sec:ablation}-B examines whether the explicit vocoder axis can be replaced under different training regimes. Tables~\ref{tab:ablation_full}--\ref{tab:axis_full} give the full results, including comparisons at matched regularization strengths.

\begin{table}[!t]
\centering
\caption{Component Ablation and Alternative Vocoder Axes for XLS-R 300M (Mean \oodseven{} EER in \%)}
\label{tab:ablation_comp}
\scriptsize
\setlength{\tabcolsep}{3pt}
\begin{tabular}{lrcrr}
\toprule
\textbf{Variant} & \textbf{Params} & \textbf{$\boldsymbol{\lambda}$} & \textbf{OOD-7} & \textbf{$\boldsymbol{\Delta}$} \\
\midrule
\oursrow \vocaxis{} (main configuration) & 24,601 & 0 & 7.95 $\pm$ 0.24 & --- \\
\multicolumn{5}{l}{\textit{Whitening}} \\
\quad w/o whitening & 24,601 & 0 & 11.59 $\pm$ 0.12 & $+3.65$ \\
\quad whitening on 19LA bona fide only & 24,601 & 0.01 & 11.60 $\pm$ 0.31 & $+3.65$ \\
\multicolumn{5}{l}{\textit{Scoring head}} \\
\quad axis term only & 24 & --- & 9.93 $\pm$ 0.10 & $+1.98$ \\
\quad residual direction only & 24,577 & 10 & 22.53 $\pm$ 0.08 & $+14.58$ \\
\quad unconstrained direction (no fixed axis) & 24,577 & --- & 7.65 $\pm$ 0.30 & $-0.30$ \\
\multicolumn{5}{l}{\textit{Training data}} \\
\quad 19LA only & 24,601 & 0.1 & 8.44 $\pm$ 0.07 & $+0.49$ \\
\quad\quad matched class shares$^\dagger$ & 24,601 & 0.1 & 8.76 $\pm$ 0.30 & $+0.81$ \\
\quad w/o vocoded copies$^\dagger$ & 24,601 & 0.01 & 9.73 $\pm$ 0.91 & $+1.78$ \\
\quad w/o reference speech$^\dagger$ & 24,601 & 0.1 & 8.87 $\pm$ 0.05 & $+0.92$ \\
\multicolumn{5}{l}{\textit{Augmentation and layers}} \\
\quad w/o RawBoost & 24,601 & 0.1 & 8.68 $\pm$ 0.13 & $+0.73$ \\
\quad lower 12 layers & 12,301 & 0 & 8.25 $\pm$ 0.21 & $+0.30$ \\
\midrule
\multicolumn{5}{l}{\textit{Axis replacement, trained on 19LA + Ref}} \\
\quad mean paired shift ($|\cos| = 0.991$) & 24,601 & 0 & 7.69 $\pm$ 0.34 & --- \\
\quad random direction (3 draws) & 24,601 & 0 & 7.83 $\pm$ 0.20 & --- \\
\quad no axis (plain linear head) & 24,577 & 0 & 8.92 $\pm$ 0.24 & --- \\
\midrule
\multicolumn{5}{l}{\textit{Alternative axes with classifier training on 19LA alone}} \\
\quad mean paired shift & 24,601 & 0.1 & 8.46 $\pm$ 0.06 & --- \\
\quad random direction (3 draws) & 24,601 & 0.01 & 12.94 $\pm$ 0.45 & --- \\
\quad no axis (plain linear head) & 24,577 & 0.01 & 14.88 $\pm$ 0.82 & --- \\
\bottomrule
\end{tabular}
\par\vspace{2pt}\noindent\parbox{\columnwidth}{\scriptsize \textit{Notes}: Shaded: main configuration. Where applicable, we select $\lambda$ separately for each variant on $\ddev$ from $\{0, 0.01, 0.1, 1, 10\}$. A dash in the $\lambda$ column denotes an unpenalized classifier. $\Delta$ denotes the difference in mean EER from the main system in percentage points. The paired bootstrap 95\% CIs for all reported differences exclude zero. Unconstrained direction: $c\,\vect{b}^\top\tilde{\vect{z}}$ without the axis term ($\ddev$: 0.060\% vs.\ 0.064\% for main). 19LA-only rows still estimate whitening and the axis from reference speech and copies. $^\dagger$Rescaled so bona fide keeps its 30\% weight share. With $\lambda$ fixed at 0.1, the main architecture yields 7.50\%. $\pm$: SD over three seeds.}
\end{table}

\subsection{Component Ablation with Hyperparameters Selected on the Development Set}
Four-corpus whitening contributes substantially to cross-corpus generalization: removing it raises the mean \oodseven{} EER from 7.95\% to 11.59\%, and estimating whitening from bona fide 19LA speech alone incurs virtually the same penalty (11.60\%; Tables~\ref{tab:ablation_comp} and~\ref{tab:ablation_full}). This benefit is not specific to \vocaxis{}: whitening the inputs with the four reference corpora also reduces the mean \oodseven{} EER of a logistic regression classifier trained on 19LA alone from 16.52\% to 14.10\%.

Within the scoring head, restricting the classifier to the orthogonal complement of the vocoder axes degrades \oodseven{} sharply to 22.53\% ($\lambda = 10$). In contrast, the 24-parameter classifier using only axial projections already reaches 9.93\%, and adding the orthogonal residual lowers the EER to 7.95\% ($\lambda = 0$). Section~\ref{sec:ablation}-B examines an unconstrained classifier without an explicit axis term.

When classifier training is restricted to 19LA alone (while retaining offline four-corpus whitening and axis estimation), $\ddev$ selects $\lambda = 0.1$, yielding 8.44\% mean \oodseven{} EER, only 0.49~pp above the main configuration; matching the 30\% bona fide class weight of the main configuration gives 8.76\%. Table~\ref{tab:lambda_pairs} compares the two training sets at each $\lambda$: across all four positive values tested, the 19LA-only classifier stays within 8.44\%--8.99\% (0.26--1.40~pp above 19LA + Ref; all paired 95\% CIs exclude zero). Without regularization ($\lambda = 0$), however, the 19LA-only EER jumps to 14.39\% (SD 3.83~pp), showing that $\ell_2$ regularization limits the loss in performance when reference data are excluded from classifier training. When reference data do enter training under matched class weights, they help only when paired: relative to 19LA alone (8.76\%), adding vocoded copies alone yields 8.87\%, whereas adding bona fide reference utterances alone degrades \oodseven{} to 9.73\%; including both achieves the lowest EER (7.95\%). Trained solely on reference utterances and their vocoded copies with no 19LA attacks, fine-tuned XLS-R + AASIST reaches 25.71\% on \oodseven{} and 28.21\% on 19LA (single run), whereas the frozen fixed-axis classifier (lower 12 layers, $\lambda = 0$, and no RawBoost) achieves 9.68\% and 1.77\%, respectively (Table~\ref{tab:diag}).

Augmentation and layer depth play smaller, targeted roles. Removing RawBoost raises mean \oodseven{} by 0.73~pp and primarily hurts telephony speech, pushing 21LA EER from 3.19\% to 7.22\% (or from 3.61\% to 7.22\% at matched $\lambda = 0.1$; Section~\ref{sec:analysis}-D). Restricting the classifier to the lower 12 layers adds 0.30~pp on \oodseven{}. Although fixing $\lambda = 0.1$ would lower \oodseven{} to 7.50\%, we report the $\ddev$-selected configuration ($\lambda = 0$) to avoid tuning on test data.

\subsection{Effect of the Choice of Axis}
The vocoder axis reflects an underlying property of the whitened space rather than a particular estimator. Replacing $\vect{q}_\ell$ with either the mean paired difference or the principal direction after random within-corpus re-pairing (five permutations for the axis-only experiment) produces nearly identical directions (layer-averaged absolute cosine similarities of 0.991 and at least 0.999) and axis-only EERs (9.93\%--10.05\%; Table~\ref{tab:axis_full}). Random unit vectors, however, fail at $35.73 \pm 1.95\%$ over ten draws (three draws for the full classifier; Table~\ref{tab:ablation_comp}). Exact utterance pairing is therefore convenient rather than essential within a corpus.

When vocoded copies are included in training (19LA + Ref, $\lambda = 0$), the full classifier partly recovers this direction on its own: across the original, mean-shift, randomly re-paired, and random axes, mean \oodseven{} stays within 7.69\%--7.96\%. Under the random-axis condition (three draws, one run each), the learned residual direction aligns with the original vocoder axis at layer-averaged absolute cosines of 0.24--0.30 at $\lambda = 0$ and 0.56 at $\lambda = 0.1$ (vs.\ roughly 0.025 for independent random vectors in 1,024 dimensions). Similarly, the unconstrained product parameterization $c\,\vect{b}$ reaches $7.65 \pm 0.30\%$ on \oodseven{} (0.060\% on $\ddev$), whereas a plain linear classifier trained with Adam yields $8.92 \pm 0.24\%$ (Table~\ref{tab:plain_linear} compares these parameterizations with and without a bias term).

When classifier training is restricted to 19LA alone, however, the choice of axis becomes decisive. With $\lambda$ selected separately on $\ddev$, the original and mean-shift axes achieve 8.44\% and 8.46\%, respectively, whereas a random axis degrades to 12.94\% ($+4.50$~pp, 95\% CI $[4.33, 4.66]$~pp) and a plain linear classifier degrades to 14.88\% ($+6.44$~pp, 95\% CI $[6.23, 6.64]$~pp). Retaining the fixed axes in \vocaxis{} thus preserves generalization when vocoded copies are excluded from classifier training, enables training-free scoring, and provides interpretable per-layer weights.

\section{Discussion and Limitations}\label{sec:discussion}
Although \vocaxis{} generalizes strongly across corpora, two acoustic regimes remain challenging: narrowband telephony (GSM and PSTN) and low-bit-rate MP3 compression, where fine-tuning may allow early encoder layers to adapt, and utterances shorter than 3\,s. On $<3$\,s utterances, mean \oodseven{} rises to 14.18\% for \vocaxis{} and 12.50\% for \vocaxislr{}, yet still beats released DPDA-GA-AASIST (16.34\%) and the three fine-tuned systems trained on 19LA + Ref (18.12\%--19.65\%). On short FSW utterances, however, \vocaxis{} reaches 28.15\%, which partly explains its gap on the full ITW and FSW corpora; combining \vocaxis{} and \vocaxislr{} narrows both gaps without affecting \oodseven{} (Section~\ref{sec:samedata}).

Performance also depends on the reference corpora and vocoders used offline. Excluding M-AILABS raises MLAAD EER from 13.81\% to 17.69\%, and excluding VoxCeleb2 raises ITW ($\ge 3$\,s) EER from 1.50\% to 2.81\%, though mean LOO \oodseven{} remains low at 8.96\%. We also checked endpoint silence because 93.75\% of M-AILABS reference utterances contain only zero-valued samples in their first and last 100~ms whereas their vocoded copies do not; nevertheless, \vocaxis{} outperforms the fine-tuned baseline in every endpoint-silence group on MLAAD and ADD23 R1 (Table~\ref{tab:silence}). Furthermore, although both reference vocoders belong to the HiFi-GAN family, our test sets span diverse synthesis paradigms (including WaveGlow~\cite{prenger2019waveglow}, neural codec TTS in CodecFake-A, MLAAD generators, and undisclosed FSW generators). To probe cross-family transfer directly, we tested FastDiff, a diffusion-based vocoder: in units of reference SD, FastDiff shifts speech by $+6.3$ along the HiFi-GAN axis (vs.\ $+8.3$ for HiFi-GAN and $+0.4$ for resampling alone). With FastDiff copies in classifier training, mean \oodseven{} is 8.81\% using the original HiFi-GAN axes, compared with 13.44\% when axes are re-estimated from FastDiff copies and 11.65\% for \vocaxislr{} (Table~\ref{tab:fastdiff}), indicating that axis estimation interacts with the training copy distribution.

Finally, our evaluation covers two SSL encoders, XLS-R 300M and WavLM-Large, and our mean \oodseven{} EER is not directly comparable to the pooled EER of 4.05\% reported for AASIST4 across 15 benchmarks~\cite{borodin2026aasist4}. Extending this geometric analysis to larger foundation encoders trained on broader speech corpora remains an important direction for future work.

\section{Conclusion}\label{sec:conclusion}
This paper presented \vocaxis{}, a lightweight speech deepfake detection framework built on frozen SSL speech representations. Rather than fine-tuning an entire SSL encoder on limited spoofing data, our approach first whitens layerwise representations using diverse bona fide speech to equalize nuisance variability, and then estimates a label-free vocoder axis at each layer from paired differences between reference utterances and their neural-vocoded copies. Building on this geometry, we derived both a training-free axis score (zero trainable parameters) and a 24,601-parameter linear classifier that combines weighted axial projections with a single learned direction in the orthogonal residual subspace.

Experimental results across 12 evaluation benchmarks, the external FSW social media corpus, and two SSL encoders (XLS-R 300M and WavLM-Large) confirm the effectiveness of this formulation. Without classifier training, averaging standardized axial projections yields a mean \oodseven{} EER of 10.50\%, surpassing all seven released 19LA-trained systems (best 13.36\%). With XLS-R 300M frozen, \vocaxis{} reduces the mean \oodseven{} EER to 7.95\% (8.96\% under leave-one-corpus-out evaluation), outperforming three detectors fine-tuned on the same data (13.99\%--15.31\%), and still achieves 8.44\% when classifier training is restricted to 19LA alone. Geometric channel analysis further demonstrates that narrowband telephony and lossy compression shift bona fide speech positively along the vocoder axes, and that RawBoost substantially reduces the resulting false alarms while keeping the encoder frozen.

In future work, we plan to extend this whitened-axis analysis to larger foundation speech encoders trained on broader multilingual data, investigate adaptive or channel-invariant projections to mitigate narrowband telephony and short-utterance degradation, and explore multi-family vocoder axes beyond HiFi-GAN and FastDiff.

\FloatBarrier
\bibliographystyle{IEEEtran}
\bibliography{refs}

\clearpage
\setcounter{section}{0}
\setcounter{table}{0}
\setcounter{figure}{0}
\renewcommand{\thesection}{S-\Roman{section}}
\renewcommand{\thesectiondis}{S-\Roman{section}.}
\renewcommand{\thetable}{S-\Roman{table}}
\renewcommand{\thefigure}{S\arabic{figure}}
\renewcommand{\theHsection}{S.\arabic{section}}
\renewcommand{\theHtable}{S.\arabic{table}}
\renewcommand{\theHfigure}{S.\arabic{figure}}
\twocolumn[{\centering\Large\bfseries Supplementary Material\par\vspace{1.2em}}]

\section{RawBoost Configuration}\label{app:rawboost}
We apply RawBoost~\cite{tak2022rawboost} (configuration~5) to speech sampled at 16~kHz with $N_{\mathrm{bands}}=5$, a frequency range of 20--8,000~Hz, bandwidths of 100--1,000~Hz, filter orders of 10--100, gain bounds $G_{\min}=G_{\max}=0$, linear/non-linear bias range 5--20, $N_f=5$, $P=10$, and $g_{\mathrm{sd}}=2$. We generate two independently augmented copies of each training utterance.

\section{Evaluation Stratified by Leading and Trailing Silence}\label{app:silence}
Following~\cite{elabid2026silence}, we examine the first and last 100~ms of each utterance. We distinguish intervals in which all samples are zero from intervals in which the maximum absolute sample value is below $10^{-4}$. Leading and trailing silence is rare in ITW and 21LA. In MLAAD, all bona fide utterances contain only zeros at both ends, whereas 39.3\% of spoofed utterances contain silence at one or both ends. In ADD23 R1, 90.5\% of bona fide and 83.5\% of spoofed utterances contain silence at one or both ends. In the M-AILABS reference set, 93.75\% of the original utterances contain only zeros at both ends. Their vocoded copies do not exhibit this pattern. Table~\ref{tab:silence} reports EERs for three mutually exclusive groups. We assign an utterance to \texttt{zero2} if both endpoints contain only zeros, to \texttt{sil} if at least one endpoint meets the silence criterion and the utterance is outside \texttt{zero2}, and to \texttt{none} otherwise. \vocaxis{} yields a lower EER than the fine-tuned baseline in each comparison. On MLAAD, its EER is lowest for F-zero2 (8.86\%) and highest for F-none (15.99\%). Only 784 spoofed utterances belong to F-zero2, so the estimate for this group should be interpreted with caution.

\begin{table}[ht]
\centering
\caption{EERs (\%) on MLAAD and ADD23 R1 by Leading and Trailing Silence Condition (XLS-R 300M)}
\label{tab:silence}
\scriptsize
\setlength{\tabcolsep}{2.5pt}
\resizebox{\columnwidth}{!}{%
\begin{tabular}{lrrr}
\toprule
\textbf{Dataset \& Stratum} & \textbf{$\boldsymbol{n_{\mathrm{bona\ fide}}/n_{\mathrm{spoof}}}$} & \textbf{\vocaxis} & \textbf{FT Base} \\
\midrule
MLAAD (real vs.\ F-zero2) & 36,000 / 784 & \textbf{8.86 $\pm$ 0.32} & 12.52 $\pm$ 3.06 \\
MLAAD (real vs.\ F-sil) & 36,000 / 13,378 & \textbf{10.29 $\pm$ 0.15} & 22.14 $\pm$ 1.81 \\
MLAAD (real vs.\ F-none) & 36,000 / 21,838 & \textbf{15.99 $\pm$ 0.58} & 28.08 $\pm$ 2.17 \\
\midrule
ADD23 R1 (real vs.\ F-zero2) & 32,418 / 7,062 & \textbf{6.32 $\pm$ 0.44} & 25.09 $\pm$ 1.64 \\
ADD23 R1 (real vs.\ F-sil) & 32,418 / 7,615 & \textbf{5.31 $\pm$ 0.30} & 20.27 $\pm$ 0.94 \\
ADD23 R1 (real vs.\ F-none) & 32,418 / 2,905 & \textbf{6.33 $\pm$ 0.32} & 21.40 $\pm$ 0.93 \\
ADD23 R1 (R-zero2 vs.\ F-zero2) & 22,299 / 7,062 & \textbf{5.92 $\pm$ 0.39} & 27.06 $\pm$ 1.62 \\
ADD23 R1 (R-none vs.\ F-none) & 3,092 / 2,905 & \textbf{7.24 $\pm$ 0.52} & 14.41 $\pm$ 0.59 \\
\bottomrule
\end{tabular}%
}
\par\vspace{3pt}\noindent\parbox{\columnwidth}{\scriptsize \textit{Notes}: Bold: lower per row. R and F denote bona fide and spoofed trials, respectively. An unqualified ``real'' denotes all bona fide trials in the corpus. FT Base denotes XLS-R + AASIST fine-tuned on 19LA. Mean $\pm$ s.d.\ over three seeds.}
\end{table}

\section{In-the-Wild Duration Breakdown}\label{app:itw}
Table~\ref{tab:itw} gives EERs for the full In-the-Wild (ITW) corpus (31,779 utterances) and for two disjoint subsets comprising 17,568 utterances of at least 3\,s and 14,211 shorter utterances.

\begin{table}[ht]
\centering
\caption{EERs (\%) on In-the-Wild by Utterance Duration}
\label{tab:itw}
\scriptsize
\setlength{\tabcolsep}{3.0pt}
\resizebox{\columnwidth}{!}{%
\begin{tabular}{lrrr}
\toprule
\textbf{System} & \textbf{ITW All} & \textbf{$\boldsymbol{\ge 3}$\,s} & \textbf{$\boldsymbol{< 3}$\,s} \\
\midrule
\vocaxislr{} (XLS-R) & \textbf{3.30} & \textbf{1.10} & \textbf{6.29} \\
XLSR-SLS (same data) & \underline{3.83} & 1.78 & \underline{6.59} \\
DPDA-GA-AASIST (same data) & 4.50 & 2.01 & 7.46 \\
\oursrow \textbf{\vocaxis{} (XLS-R, ours)} & 5.12 & \underline{1.50} & 9.47 \\
XLS-R + AASIST (Frozen, whit.) & 6.19 & 2.72 & 10.19 \\
XLS-R + AASIST (FT, 19LA+Ref) & 6.00 & 2.47 & 8.85 \\
XLS-R + AASIST (Frozen, unwhit.) & 6.26 & 2.95 & 10.74 \\
\vocaxis{} (WavLM-Large) & 7.42 & 3.82 & 12.37 \\
XLS-R + AASIST (FT, 19LA) & 11.51 & 6.08 & 16.79 \\
\midrule
DPDA-GA-AASIST~\cite{truong2026dpda} & 5.42 & 3.93 & 7.41 \\
XLSR-Mamba~\cite{xiao2024xlsrmamba} & 6.65 & 4.31 & 9.44 \\
XLSR-SLS~\cite{zhang2024sls} & 7.46 & 4.73 & 11.01 \\
XLSR-Conformer-TCM~\cite{truong2024tcm} & 7.85 & 4.68 & 12.82 \\
W2V2-AASIST~\cite{tak2022wav2vec} & 11.20 & 9.30 & 13.76 \\
AASIST~\cite{jung2022aasist} & 43.00 & 42.43 & 43.50 \\
AASIST-L~\cite{jung2022aasist} & 44.47 & 44.47 & 44.14 \\
\bottomrule
\end{tabular}%
}
\par\vspace{3pt}\noindent\parbox{\columnwidth}{\scriptsize \textit{Notes}: Bold: lowest; underline: second lowest. Multi-seed rows report 3-seed means.}
\end{table}

\section{Bona Fide Rejection Rates by Codec}\label{app:det_far}
For each system in Table~\ref{tab:codec_far_full}, we determine the EER threshold over all codecs using ASVspoof 2021 LA trials of at least 3\,s. We then report the percentage of bona fide trials rejected for each codec at that threshold. For systems with multiple runs, we determine the threshold separately for each run.

\begin{table*}[ht]
\centering
\caption{Bona Fide Rejection Rates (\%) by Codec at the Overall EER Threshold of Each System on ASVspoof 2021 LA (Utterances of at Least 3\,s)}
\label{tab:codec_far_full}
\scriptsize
\setlength{\tabcolsep}{4.5pt}
\begin{tabular}{lrrrrrrr}
\toprule
\textbf{System} & \textbf{\texttt{none}} & \textbf{\texttt{alaw}} & \textbf{\texttt{ulaw}} & \textbf{\texttt{g722}} & \textbf{\texttt{opus}} & \textbf{\texttt{pstn}} & \textbf{\texttt{gsm}} \\
\midrule
\oursrow \textbf{\vocaxis{} (main, $\lambda=0$, +RB)} & \textbf{0.00} & 0.59 & 0.52 & \textbf{0.14} & 1.66 & 5.76 & 13.56 \\
\vocaxis{} ($\lambda=0.1$, +RB) & \textbf{0.00} & \underline{0.19} & \textbf{0.29} & \textbf{0.14} & 1.45 & 14.47 & 8.66 \\
\vocaxis{} ($\lambda=0.1$, w/o RB) & \textbf{0.00} & 0.33 & 0.60 & \textbf{0.14} & 10.59 & 20.70 & 18.08 \\
Fine-tuned XLS-R + AASIST (19LA) & 0.64 & 0.94 & 1.12 & 0.64 & 1.57 & 4.91 & 5.25 \\
\midrule
W2V2-AASIST~\cite{tak2022wav2vec} & 0.35 & 0.28 & \underline{0.36} & 0.43 & \textbf{1.07} & 2.34 & \underline{3.60} \\
XLSR-SLS~\cite{zhang2024sls} & \underline{0.21} & 0.28 & \underline{0.36} & \underline{0.28} & 1.42 & 4.60 & 14.83 \\
DPDA-GA-AASIST~\cite{truong2026dpda} & \underline{0.21} & \textbf{0.14} & \textbf{0.29} & \underline{0.28} & \underline{1.14} & \underline{1.63} & 6.07 \\
XLSR-Conformer-TCM~\cite{truong2024tcm} & \underline{0.21} & 0.21 & \underline{0.36} & \underline{0.28} & 1.35 & 5.95 & 11.23 \\
XLSR-Mamba~\cite{xiao2024xlsrmamba} & 0.50 & 0.50 & 0.50 & 0.43 & 1.50 & \textbf{1.56} & \textbf{2.19} \\
\bottomrule
\end{tabular}
\par\vspace{3pt}\noindent\parbox{\textwidth}{\scriptsize \textit{Notes}: Bold: lowest; underline: second lowest. Multi-seed rows report 3-seed means.}
\end{table*}

\section{Results on the Official ASVspoof Trial Lists}\label{app:official}
For each of the seven released checkpoints, the EER on the corresponding 19LA or 21LA evaluation list agrees with the published value to two decimal places (Table~\ref{tab:released_repro}). Table~\ref{tab:official} reports tie-aware EER (\%) under the official ASVspoof 2019 LA, 2021 LA, and 2021 DF protocols across all trials, including clips shorter than 3\,s. On 2021 LA eval, \vocaxis{} yields an EER of 4.14\%, compared with 0.82\%--2.95\% for the five released fine-tuned SSL systems and 2.01\% for our XLS-R + AASIST baseline trained on 19LA. Approximately 69\% of the trials across the three official 21LA subsets are shorter than 3\,s. On the 21LA hidden subset, from which nonspeech frames were removed~\cite{asvspoof2021evalpkg}, \vocaxis{} has the lowest mean EER (9.60\%). Its EER is 2.3 times that on the evaluation subset. The corresponding ratios for the released fine-tuned SSL systems range from 3.9 to 18.5. On all 533,928 trials of the 21DF evaluation subset, \vocaxis{} yields the lowest mean EER (1.60\%), compared with 1.95\%--3.60\% for the five systems retrained on 19LA + Ref. Restricting the analysis to utterances of at least 3\,s gives 0.61\%.

\begin{table*}[!t]
\centering
\caption{Results on the Official ASVspoof 2019 LA, 2021 LA, and 2021 DF Trial Lists (Tie-Aware EER \%; All Trials Including $<3$\,s Unless Noted)}
\label{tab:official}
\scriptsize
\setlength{\tabcolsep}{3.4pt}
\resizebox{\textwidth}{!}{%
\begin{tabular}{lccccccc}
\toprule
\textbf{System} & \textbf{19LA eval} & \textbf{21LA eval} & \textbf{21LA progress} & \textbf{21LA hidden} & \textbf{21LA All} & \textbf{21DF eval} & \textbf{21DF eval $\boldsymbol{\ge 3}$\,s} \\
 & \textbf{(71,237)} & \textbf{(148,176)} & \textbf{(16,464)} & \textbf{(16,926)} & \textbf{(181,566)} & \textbf{(533,928)} & \textbf{(248,202)} \\
\midrule
\oursrow \textbf{\vocaxis{} (ours)} & 0.46 $\pm$ 0.05 & 4.14 $\pm$ 0.46 & 3.95 $\pm$ 0.74 & \textbf{9.60 $\pm$ 1.00} & \underline{6.14 $\pm$ 0.34} & \textbf{1.60 $\pm$ 0.16} & \textbf{0.61 $\pm$ 0.11} \\
Fine-tuned XLS-R + AASIST (19LA) & 0.48 $\pm$ 0.13 & 2.01 $\pm$ 0.25 & 2.08 $\pm$ 0.43 & 17.27 $\pm$ 1.76 & 8.31 $\pm$ 0.56 & 5.15 $\pm$ 1.29 & 3.11 $\pm$ 0.74 \\
\midrule
\multicolumn{8}{l}{\textit{Trained on our data (19LA + Ref)}} \\
Fine-tuned XLS-R + AASIST & 0.89 $\pm$ 0.06 & 3.55 $\pm$ 0.45 & 3.49 $\pm$ 0.40 & 12.76 $\pm$ 0.13 & 6.92 $\pm$ 0.43 & 2.07 $\pm$ 0.04 & 1.15 $\pm$ 0.04 \\
DPDA-GA-AASIST & 2.16 $\pm$ 1.83 & 5.50 $\pm$ 0.28 & 6.02 $\pm$ 0.18 & 9.94 $\pm$ 0.77 & 6.78 $\pm$ 0.37 & 1.95 $\pm$ 0.18 & \underline{0.93 $\pm$ 0.10} \\
XLSR-SLS & 1.15 $\pm$ 0.54 & 7.86 $\pm$ 1.31 & 9.00 $\pm$ 1.52 & \underline{9.93 $\pm$ 0.35} & 8.26 $\pm$ 1.16 & 2.33 $\pm$ 0.47 & 1.07 $\pm$ 0.19 \\
Frozen XLS-R + AASIST (unwhitened) & 3.11 $\pm$ 1.14 & 12.68 $\pm$ 3.93 & 13.31 $\pm$ 3.57 & 12.19 $\pm$ 0.75 & 12.72 $\pm$ 3.52 & 3.21 $\pm$ 0.33 & 1.50 $\pm$ 0.18 \\
Frozen XLS-R + AASIST (whitened) & 4.46 $\pm$ 2.42 & 11.33 $\pm$ 2.16 & 10.99 $\pm$ 2.74 & 11.82 $\pm$ 2.02 & 11.37 $\pm$ 2.12 & 3.60 $\pm$ 0.83 & 1.47 $\pm$ 0.33 \\
\midrule
\multicolumn{8}{l}{\textit{Released systems trained on 19LA}} \\
AASIST~\cite{jung2022aasist} & 0.83 & 11.46 & 12.55 & 39.95 & 15.85 & 21.07 & 18.98 \\
AASIST-L~\cite{jung2022aasist} & 0.99 & 12.69 & 13.37 & 35.09 & 15.68 & 20.06 & 17.52 \\
W2V2-AASIST~\cite{tak2022wav2vec} & 0.22 & \textbf{0.82} & \textbf{0.63} & 15.26 & 8.16 & 6.62 & 4.99 \\
XLSR-SLS~\cite{zhang2024sls} & 0.23 & 2.87 & 1.91 & 11.23 & 7.72 & \underline{1.91} & 1.02 \\
DPDA-GA-AASIST~\cite{truong2026dpda} & \underline{0.16} & 1.45 & \underline{0.85} & 11.12 & \textbf{5.26} & 2.13 & 1.35 \\
XLSR-Conformer-TCM~\cite{truong2024tcm} & \textbf{0.15} & 2.95 & 2.03 & 18.35 & 7.05 & 2.07 & 0.99 \\
XLSR-Mamba~\cite{xiao2024xlsrmamba} & 0.42 & \underline{0.93} & 0.91 & 12.96 & 6.38 & 4.57 & 2.48 \\
\bottomrule
\end{tabular}%
}
\par\vspace{3pt}\noindent\parbox{\textwidth}{\scriptsize \textit{Notes}: Bold: lowest; underline: second lowest. $\pm$: s.d.\ over three seeds. For each published system, we use the released checkpoint trained on 19LA.}
\end{table*}

Table~\ref{tab:dcf} reports minimum tandem detection costs (min t-DCF) for 19LA and 21LA and minimum detection costs (minDCF) for the ASVspoof 5 subset. min t-DCF largely follows the EER ranking under the official LA protocols: the best fine-tuned systems yield lower costs than \vocaxis{} on the 19LA and 21LA evaluation subsets, whereas on the 21LA hidden subset the two frozen whitened heads (\vocaxislr{} 0.492, \vocaxis{} 0.507) are comparable to the best detector retrained on our data (DPDA-GA-AASIST, 0.489) and below all released systems (0.522--0.985). On the ASVspoof 5 subset, \vocaxis{} achieves a minDCF of 0.362, below all released systems (0.422--0.944) and detectors retrained on our data (0.373--0.461).

\begin{table*}[!t]
\centering
\caption{Minimum t-DCF on the Official ASVspoof 2019 and 2021 LA Trial Lists and minDCF on the ASVspoof 5 Subset (Lower Is Better)}
\label{tab:dcf}
\scriptsize
\setlength{\tabcolsep}{4.0pt}
\begin{tabular}{lcccc}
\toprule
 & \multicolumn{3}{c}{\textbf{min t-DCF}} & \textbf{minDCF} \\
\cmidrule(lr){2-4}
\textbf{System} & \textbf{19LA eval} & \textbf{21LA eval} & \textbf{21LA hidden} & \textbf{ASV5 50k} \\
\midrule
\oursrow \textbf{\vocaxis{} (ours)} & 0.0127 $\pm$ 0.0013 & 0.2850 $\pm$ 0.0105 & 0.5068 $\pm$ 0.0209 & \textbf{0.3619 $\pm$ 0.0221} \\
\vocaxislr{} & 0.0072 & 0.3147 & \underline{0.4917} & 0.3777 \\
Training-free axis score & 0.2043 & 0.8990 & 0.7394 & 0.4081 \\
FT XLS-R + AASIST (19LA) & 0.0154 $\pm$ 0.0042 & 0.2399 $\pm$ 0.0059 & 0.6897 $\pm$ 0.0521 & 0.4420 $\pm$ 0.0089 \\
\midrule
\multicolumn{5}{l}{\textit{Trained on our data (19LA + Ref)}} \\
FT XLS-R + AASIST & 0.0291 $\pm$ 0.0018 & 0.2771 $\pm$ 0.0129 & 0.5549 $\pm$ 0.0106 & 0.4316 $\pm$ 0.0043 \\
FT DPDA-GA-AASIST & 0.0490 $\pm$ 0.0248 & 0.3113 $\pm$ 0.0115 & \textbf{0.4892 $\pm$ 0.0097} & 0.3950 $\pm$ 0.0282 \\
FT XLSR-SLS & 0.0335 $\pm$ 0.0149 & 0.3681 $\pm$ 0.0234 & 0.5144 $\pm$ 0.0189 & 0.4237 $\pm$ 0.0259 \\
Frozen XLS-R + AASIST (unwhitened) & 0.0839 $\pm$ 0.0283 & 0.4505 $\pm$ 0.0754 & 0.5610 $\pm$ 0.0159 & 0.4611 $\pm$ 0.0075 \\
Frozen XLS-R + AASIST (whitened) & 0.1050 $\pm$ 0.0439 & 0.4216 $\pm$ 0.0165 & 0.5437 $\pm$ 0.0323 & \underline{0.3734 $\pm$ 0.0425} \\
\midrule
\multicolumn{5}{l}{\textit{Released 19LA-trained checkpoints}} \\
AASIST~\cite{jung2022aasist} & 0.0275 & 0.5080 & 0.9853 & 0.8866 \\
AASIST-L~\cite{jung2022aasist} & 0.0310 & 0.5431 & 0.9528 & 0.9439 \\
W2V2-AASIST~\cite{tak2022wav2vec} & 0.0069 & \textbf{0.2065} & 0.6104 & 0.4773 \\
XLSR-SLS~\cite{zhang2024sls} & 0.0061 & 0.2571 & 0.5222 & 0.5394 \\
DPDA-GA-AASIST~\cite{truong2026dpda} & \textbf{0.0033} & 0.2257 & 0.5226 & 0.5039 \\
XLSR-Conformer-TCM~\cite{truong2024tcm} & \underline{0.0040} & 0.2676 & 0.7467 & 0.5183 \\
XLSR-Mamba~\cite{xiao2024xlsrmamba} & 0.0130 & \underline{0.2099} & 0.5570 & 0.4224 \\
\bottomrule
\end{tabular}
\par\vspace{2pt}\noindent\parbox{\textwidth}{\scriptsize \textit{Notes}: Bold: lowest; underline: second lowest. We compute min t-DCF using the official ASVspoof 2019 and 2021 scripts, the ASV scores supplied by the organizers and the corresponding LA trial lists in Table~\ref{tab:official}. For systems retrained in this study, we use the checkpoints selected on $\ddev$. Scores are negated once before the official t-DCF scripts; minDCF on the ASVspoof 5 subset is computed directly from the spoofing scores with the Track 1 cost parameters ($P_{\mathrm{spoof}} = 0.05$, $C_{\mathrm{miss}} = 1$, $C_{\mathrm{fa}} = 10$) on the 49,864-trial list of the main paper. $\pm$: s.d.\ over three seeds. For W2V2-AASIST, we obtain a min t-DCF of 0.2065 on the 21LA evaluation subset, compared with the published value of 0.2066.}
\end{table*}

\section{Overlap Between Reference and Evaluation Data}\label{app:overlap}
Table~\ref{tab:overlap} summarizes our file-level and speaker-level overlap audits between all reference/training corpora and the test benchmarks. We compared SHA-256 hashes of decoded waveforms and checked the first second of each recording. We found no matching files between the reference and training data on one side and the evaluation lists on the other, including the full ITW list. We compared speaker and book identifiers in the M-AILABS reference set with those in the bona fide portion of MLAAD by exact metadata matching. For the spoofed portion of MLAAD, 6,685 utterances used voice prompts from speakers represented in the M-AILABS reference set (Table~\ref{tab:overlap}). Mapping the 2,000 VoxCeleb2 reference identities to speaker names reveals two shared public figures in ITW (4 reference clips, 230 ITW clips); excluding them changes \vocaxis{} ITW EER by at most 0.013~pp (1.50\% $\to$ 1.50\% on $\ge 3$\,s; 5.12\% $\to$ 5.13\% on All). Speaker identifiers are unavailable for ADD 2022 and ADD 2023. We therefore assess sensitivity to ADD reference data by excluding them in the LOO evaluation.

\begin{table*}[!t]
\centering
\caption{Overlap Between Reference and Evaluation Data and the Effect of Excluding Individual Reference Corpora (\vocaxis, EER \%)}
\label{tab:overlap}
\scriptsize
\setlength{\tabcolsep}{4.0pt}
\resizebox{\textwidth}{!}{%
\begin{tabular}{llll}
\toprule
\textbf{Reference $\boldsymbol{\leftrightarrow}$ Test} & \textbf{File overlap} & \textbf{Speaker overlap} & \textbf{Effect} \\
\midrule
M-AILABS $\leftrightarrow$ MLAAD & 0 & 0 speakers, 0 books (bona fide; metadata match) & LOO (no M-AILABS): MLAAD $13.81 \to 17.69$ \\
VoxCeleb2 $\leftrightarrow$ ITW & 0 & 2 speakers (4 ref.\ clips; 230 ITW clips) & excluded: ITW All $5.12 \to 5.13$; LOO (no VoxCeleb2): ITW $\ge 3$\,s $1.50 \to 2.81$ \\
ADD 2022 train $\leftrightarrow$ ADD22/23 & 0 & not available (no speaker IDs) & LOO (no ADD) \\
19LA train $\leftrightarrow$ 19LA/21LA/21DF & 0 & official disjoint split & --- \\
\bottomrule
\end{tabular}%
}
\par\vspace{2pt}\noindent\parbox{\textwidth}{\scriptsize \textit{Notes}: Voice prompts for 6,685 spoofed MLAAD utterances came from speakers in the M-AILABS reference set.}
\end{table*}

\section{Reproduction of Released Checkpoints}\label{app:released_repro}
For each released system in Table~III of the main paper, we ran inference once using a single publicly available checkpoint. Table~\ref{tab:released_repro} compares our EER on each system's published evaluation list with the published value.

\begin{table}[!t]
\centering
\caption{Published and Reproduced EERs (\%) for Released 19LA-Trained Systems on the Corresponding Evaluation Lists}
\label{tab:released_repro}
\scriptsize
\setlength{\tabcolsep}{3.5pt}
\begin{tabular}{llccc}
\toprule
\textbf{System} & \textbf{List} & \textbf{Published} & \textbf{Ours} & \textbf{Samples} \\
\midrule
AASIST~\cite{jung2022aasist} & 19LA eval & 0.83 & 0.8294 & 64,600 \\
AASIST-L~\cite{jung2022aasist} & 19LA eval & 0.99 & 0.9862 & 64,600 \\
W2V2-AASIST~\cite{tak2022wav2vec} & 21LA eval & 0.82 & 0.8248 & 64,600 \\
XLSR-SLS~\cite{zhang2024sls} & 21LA eval & 2.87 & 2.8685 & 64,600 \\
DPDA-GA-AASIST~\cite{truong2026dpda} & 19LA eval & 0.16$^\ast$ & 0.1632 & 66,800 \\
XLSR-Conformer-TCM~\cite{truong2024tcm} & 19LA eval & 0.15$^\ast$ & 0.1471 & 66,800 \\
XLSR-Mamba~\cite{xiao2024xlsrmamba} & 21LA eval & 0.93 & 0.9314 & 66,800 \\
\bottomrule
\end{tabular}
\par\vspace{2pt}\noindent\parbox{\columnwidth}{\scriptsize \textit{Notes}: Published EERs are taken from the original papers or the authors' repositories unless marked with an asterisk. For the two marked systems, the 19LA EERs are taken from the released model cards (Speech Anti-Spoofing Arena results, \url{https://huggingface.co/spaces/SpeechAntiSpoofingBenchmarks/SpeechAntiSpoofingArena}). 19LA eval: full list (71,237 trials); 21LA eval: official evaluation subset (148,176 trials). The last column gives the number of samples taken from the start of each utterance. Shorter utterances are repeated to obtain the required length.}
\end{table}

\section{Linear-Head Parameterizations}\label{app:plain_linear}
For the Adam-based classifiers, we use the same RawBoost-augmented data, a learning rate of $10^{-2}$, a mini-batch size of 256 and at most 60 epochs. We select the stopping epoch on $\ddev$ and repeat training with three random seeds. For the product parameterization, we draw $\vect{b} \sim \mathcal{N}(\vect{0}, \mat{I}/D)$ and $c \sim \mathcal{N}(0,1)$. For the matched initialization of the plain linear classifier, we set $\vect{w} = c\,\vect{b}$. With the matched initialization, the plain linear classifier yields a mean \oodseven{} EER of 8.92\%, compared with 7.95\% for \vocaxis{}. A single unconstrained product direction yields 7.65\% on \oodseven{} and 0.060\% on $\ddev$, compared with 0.064\% for \vocaxis{} on $\ddev$ (Table~\ref{tab:plain_linear}). On WavLM-Large, the plain Adam linear head reaches 10.76\% \oodseven{} vs.\ 10.62\% for \vocaxis.

\begin{table}[!t]
\centering
\caption{Linear Classifier Parameterizations on the Same Training Data (XLS-R 300M, EER in \%, Paired Bootstrap 95\% CIs for Differences Relative to \vocaxis)}
\label{tab:plain_linear}
\scriptsize
\setlength{\tabcolsep}{2.2pt}
\resizebox{\columnwidth}{!}{%
\begin{tabular}{llrrrl}
\toprule
\textbf{Head} & \textbf{Score} & \textbf{Params} & \textbf{$\boldsymbol{\ddev}$} & \textbf{OOD-7} & \textbf{$\boldsymbol{\Delta}$ [95\% CI]} \\
\midrule
Linear (Gaussian initialization) & $\vect{w}^\top\tilde{\vect{z}} + b_0$ & 24,577 & 0.121 & 9.00 $\pm$ 0.09 & $+1.05$ $[+0.96, +1.14]$ \\
Plain linear (\vocaxis{} init) & $\vect{w}^\top\tilde{\vect{z}} + b_0$ & 24,577 & 0.104 & 8.92 $\pm$ 0.24 & $+0.97$ $[+0.88, +1.08]$ \\
Plain linear, no bias & $\vect{w}^\top\tilde{\vect{z}}$ & 24,576 & 0.144 & 10.32 $\pm$ 1.18 & $+2.37$ $[+2.25, +2.51]$ \\
Product & $c\,\vect{b}^\top\tilde{\vect{z}}$ & 24,577 & 0.060 & 7.65 $\pm$ 0.30 & $-0.30$ $[-0.34, -0.24]$ \\
Product + bias & $c\,\vect{b}^\top\tilde{\vect{z}} + b_0$ & 24,578 & 0.075 & 8.22 $\pm$ 0.53 & $+0.27$ $[+0.21, +0.35]$ \\
Axis + product (no projection) & $\vect{a}^\top\vect{s} + c\,\vect{b}^\top\tilde{\vect{z}}$ & 24,601 & 0.064 & 7.59 $\pm$ 0.07 & $-0.36$ $[-0.40, -0.31]$ \\
\vocaxislr{} (L-BFGS) & $\vect{w}^\top\tilde{\vect{z}} + b_0$ & 24,577 & 0.074 & 8.72 & $+0.77$ $[+0.68, +0.86]$ \\
\oursrow \vocaxis{} & $\vect{a}^\top\vect{s} + c\,(\mat{P}\vect{b})^\top\tilde{\vect{z}}$ & 24,601 & 0.064 & 7.95 $\pm$ 0.24 & --- \\
\bottomrule
\end{tabular}%
}
\par\vspace{3pt}\noindent\parbox{\columnwidth}{\scriptsize \textit{Notes}: Shading indicates the main configuration. For classifiers trained with Adam, we report the mean and sample standard deviation over three runs. \vocaxislr{} is fitted once using L-BFGS. Positive differences indicate higher EERs than \vocaxis.}
\end{table}

\section{Development-Set Composition}\label{app:selection}
We repeated model selection using either the 19LA development set alone ($D_{19}$) or the 19LA and ASVspoof 5 development sets together ($D_{19+5}$). Neither condition includes ADD 2022 development data (Table~\ref{tab:selection}). The same \vocaxislr{} model is selected in all three cases, yielding 8.72\% on \oodseven{} and 9.93\% under LOO evaluation. The training-free axis score requires no model selection.

\begin{table}[!t]
\centering
\caption{Effect of Development Set Composition on Model Selection (XLS-R 300M, EER \%: OOD-7 / LOO)}
\label{tab:selection}
\scriptsize
\setlength{\tabcolsep}{3.5pt}
\resizebox{\columnwidth}{!}{%
\begin{tabular}{lrrr}
\toprule
\textbf{System} & \textbf{$\boldsymbol{\ddev}$ (Main)} & \textbf{19LA dev ($\boldsymbol{D_{19}}$)} & \textbf{19LA+ASV5 ($\boldsymbol{D_{19+5}}$)} \\
\midrule
\oursrow \vocaxis{} & 7.95 $\pm$ 0.24 / 8.96 & 7.62 $\pm$ 0.10 / 8.34 & 7.54 $\pm$ 0.17 / 8.33 \\
Plain linear head (Adam) & 9.00 / 9.69 & 8.89 / 9.77 & 9.07 / 9.46 \\
Training-free axis score (no sel.) & 10.50 / 12.35 & 10.50 / 12.35 & 10.50 / 12.35 \\
Subspace norm ($m$ selected on development data) & 17.81 / 22.62 & 25.68 / 25.68 & 14.12 / 16.53 \\
\bottomrule
\end{tabular}%
}
\par\vspace{3pt}\noindent\parbox{\columnwidth}{\scriptsize \textit{Notes}: Shaded: main configuration. $\pm$: s.d.\ over three seeds.}
\end{table}

\section{Full-Duration Evaluation and Single-Window Inference}\label{app:fullduration}
To include utterances shorter than 3\,s, we reinstate them in the six $\ge 3$\,s OOD sets using each corpus's original sampling fraction, giving full-duration lists of 77,858 (MLAAD), 84,127 (ADD23 R1), 97,175 (ADD22 T1), 94,698 (ADD23 R2), 13,323 (CodecFake-A) and 4,296 (WaveFake) utterances, and use all 31,779 In-the-Wild utterances (Table~\ref{tab:fulldur_sys}). The short-duration subset of WaveFake contains only 37 bona fide and 259 spoofed utterances, so its EER estimate may be sensitive to individual trials. With a single 4\,s segment from the start of each utterance, the mean \oodseven{} EER is $8.25 \pm 0.47\%$ for \vocaxis{} and 8.51\% for \vocaxislr{}. With a single 3\,s segment, the corresponding values are $9.24 \pm 0.54\%$ and 9.16\%.

\begin{table}[!t]
\centering
\caption{Mean OOD-7 EERs (\%) for All Utterances and for Each Duration Group}
\label{tab:fulldur_sys}
\scriptsize
\setlength{\tabcolsep}{3.2pt}
\resizebox{\columnwidth}{!}{%
\begin{tabular}{lrrr}
\toprule
\textbf{System} & \textbf{Full OOD-7} & \textbf{$\boldsymbol{<3}$\,s OOD-7} & \textbf{$\boldsymbol{\ge 3}$\,s OOD-7} \\
\midrule
\oursrow \textbf{\vocaxis{} (ours)} & \textbf{10.17 $\pm$ 0.62} & \underline{14.18 $\pm$ 0.48} & \textbf{7.95 $\pm$ 0.24} \\
\vocaxislr{} & \underline{10.25} & \textbf{12.50} & \underline{8.72} \\
Training-free axis score & 13.45 & 17.33 & 10.50 \\
DPDA-GA-AASIST~\cite{truong2026dpda} & 14.61 & 16.34 & 13.36 \\
XLSR-SLS (same data) & 15.29 $\pm$ 1.58 & 18.12 $\pm$ 2.29 & 13.99 $\pm$ 1.47 \\
DPDA-GA-AASIST (same data) & 16.26 $\pm$ 1.90 & 18.45 $\pm$ 1.77 & 15.13 $\pm$ 1.76 \\
XLSR-SLS~\cite{zhang2024sls} & 16.42 & 19.01 & 14.98 \\
Fine-tuned XLS-R + AASIST (same data) & 16.48 $\pm$ 0.37 & 19.65 $\pm$ 0.63 & 15.31 $\pm$ 0.52 \\
XLSR-Conformer-TCM~\cite{truong2024tcm} & 17.70 & 19.73 & 16.17 \\
XLSR-Mamba~\cite{xiao2024xlsrmamba} & 18.77 & 22.02 & 16.79 \\
Fine-tuned XLS-R + AASIST (19LA) & 19.49 & 23.17 & 16.52 \\
W2V2-AASIST~\cite{tak2022wav2vec} & 19.56 & 21.20 & 17.97 \\
AASIST~\cite{jung2022aasist} & 36.04 & 36.10 & 35.94 \\
AASIST-L~\cite{jung2022aasist} & 36.34 & 36.19 & 36.05 \\
\bottomrule
\end{tabular}%
}
\par\vspace{3pt}\noindent\parbox{\columnwidth}{\scriptsize \textit{Notes}: Bold: lowest; underline: second lowest. $\pm$: s.d.\ over three seeds.}
\end{table}

\section{External Validation on Fake Speech Wild and Score Fusion}\label{app:fsw}
Table~\ref{tab:fsw} reports evaluation results on Fake Speech Wild (FSW)~\cite{xie2025fsw} (108,203 Chinese social-media utterances: 54,104 bona fide, 54,099 spoofed; undisclosed generators). The OOD-8 EER is the unweighted mean of the EERs on the seven \oodseven{} test sets and on FSW utterances of at least 3\,s. Excluding ADD reference speech and its vocoded copies has little effect on the EER for the full FSW corpus (17.83\% All / 13.60\% $\ge 3$\,s / 28.33\% $<3$\,s).

\label{app:fusion}We standardize each system's scores using its mean and standard deviation on the bona fide reference utterances. Let $z_{\mathrm{V}}$ and $z_{\mathrm{LR}}$ denote the resulting standardized scores. The fused score is $w z_{\mathrm{V}} + (1-w) z_{\mathrm{LR}}$, where $w \in \{0, 0.25, 0.5, 0.75, 1\}$. We select $w$ on $\ddev$ using results averaged over the three \vocaxis{} runs. The selected weight is $w = 0.5$. The development EER is 0.057\%, compared with 0.064\% for \vocaxis{} and 0.074\% for \vocaxislr{}. Fusion changes the mean \oodseven{} EER from 7.95\% to 7.94\% (difference of $-0.01$~pp, 95\% CI $[-0.07, 0.06]$~pp). It reduces the EER from 5.12\% to 3.96\% on full ITW, from 18.18\% to 16.75\% on full FSW and from 10.17\% to 9.88\% on full-duration \oodseven{}. For FSW utterances of at least 3\,s, the fused EER is 11.69\%. For $w = 0.25$ and $w = 0.75$, the mean \oodseven{} EERs are 8.24\% and 7.85\%, respectively, and the corresponding development EERs are 0.062\% and 0.063\%. The development EERs for the three intermediate weights tested differ by at most 0.006~pp.

\begin{table}[!t]
\centering
\caption{EERs (\%) on Fake Speech Wild by Duration and Mean EERs (\%) on OOD-8}
\label{tab:fsw}
\scriptsize
\setlength{\tabcolsep}{2.6pt}
\resizebox{\columnwidth}{!}{%
\begin{tabular}{lcr}
\toprule
\textbf{System} & \textbf{FSW (All / $\boldsymbol{\ge 3}$\,s / $\boldsymbol{<3}$\,s)} & \textbf{OOD-8} \\
\midrule
\vocaxislr{} & \textbf{16.38} / \textbf{11.95} / \underline{24.11} & 9.12 \\
XLS-R + AASIST (same data) & \underline{17.27 $\pm$ 1.95} / 13.25 $\pm$ 1.66 / \textbf{23.59 $\pm$ 1.84} & 15.05 \\
\oursrow \textbf{\vocaxis{} (ours)} & 18.18 $\pm$ 1.43 / \underline{12.77 $\pm$ 0.56} / 28.15 $\pm$ 1.54 & \textbf{8.55 $\pm$ 0.27} \\
\vocaxis{} (ADD references excluded) & 17.83 $\pm$ 0.75 / 13.60 $\pm$ 0.52 / 28.33 $\pm$ 1.00 & \underline{8.89 $\pm$ 0.17} \\
XLSR-SLS (same data) & 19.94 $\pm$ 2.45 / 15.95 $\pm$ 2.66 / 27.08 $\pm$ 3.46 & 14.24 $\pm$ 1.62 \\
DPDA-GA-AASIST (same data) & 21.98 $\pm$ 5.81 / 18.02 $\pm$ 6.84 / 29.79 $\pm$ 4.12 & 15.49 $\pm$ 2.39 \\
\vocaxis{} (drop VoxCeleb2 ref.) & 25.43 / 19.69 / 33.06 & 10.30 \\
Training-free axis score & 25.98 / 17.31 / 34.99 & 11.35 \\
Training-free subspace norm ($m\!=\!3$) & 27.60 / 21.08 / 43.93 & 18.22 \\
\midrule
XLSR-SLS~\cite{zhang2024sls} & 34.42 / 32.41 / 39.25 & 17.15 \\
DPDA-GA-AASIST~\cite{truong2026dpda} & 34.72 / 33.64 / 38.48 & 15.90 \\
XLSR-Mamba~\cite{xiao2024xlsrmamba} & 35.98 / 35.65 / 37.63 & 19.15 \\
Fine-tuned XLS-R + AASIST (19LA) & 37.18 / 36.24 / 43.24 & 18.99 \\
XLSR-Conformer-TCM~\cite{truong2024tcm} & 38.19 / 35.48 / 42.05 & 18.58 \\
W2V2-AASIST~\cite{tak2022wav2vec} & 38.32 / 37.49 / 42.69 & 20.41 \\
AASIST~\cite{jung2022aasist} & 53.42 / 55.59 / 50.52 & 38.40 \\
AASIST-L~\cite{jung2022aasist} & 57.03 / 59.46 / 52.85 & 38.98 \\
\bottomrule
\end{tabular}%
}
\par\vspace{3pt}\noindent\parbox{\columnwidth}{\scriptsize \textit{Notes}: Bold: lowest; underline: second lowest. $\pm$: s.d.\ over three seeds.}
\end{table}

\section{CodecFake Resynthesis Subsets C1--C7}\label{app:codecfake_c}
The C1--C7 subsets of CodecFake~\cite{xie2024codecfake} contain speech resynthesized by seven neural codecs. We evaluate these subsets separately from CodecFake-A and follow the CodecFake convention of assigning resynthesized utterances to the spoof class (Table~\ref{tab:codecfake_c}). For each codec, we compare 4,972--5,000 resynthesized utterances with the same 7,810 bona fide utterances. The ``All'' column reports the pooled EER for the 34,972 resynthesized utterances and the 7,810 bona fide utterances.

\begin{table*}[!t]
\centering
\caption{EERs (\%) on CodecFake C1--C7 with Resynthesized Speech Labeled as Spoofed}
\label{tab:codecfake_c}
\scriptsize
\setlength{\tabcolsep}{3.5pt}
\begin{tabular}{lrrrrrrrr}
\toprule
\textbf{System} & \textbf{C1} & \textbf{C2} & \textbf{C3} & \textbf{C4} & \textbf{C5} & \textbf{C6} & \textbf{C7} & \textbf{All} \\
\midrule
AASIST & 38.52 & 51.00 & 58.36 & 45.02 & 61.54 & 45.30 & 51.64 & 50.87 \\
AASIST-L & 38.84 & 50.92 & 48.06 & 41.86 & 64.25 & 37.29 & 51.20 & 48.32 \\
W2V2-AASIST & 22.79 & 41.64 & 44.32 & 29.58 & 29.88 & 45.64 & 46.48 & 37.96 \\
XLSR-SLS & 3.57 & 29.00 & 24.92 & 8.21 & 10.06 & 39.94 & 38.66 & 23.26 \\
DPDA-GA-AASIST & 12.65 & 37.52 & 42.70 & 17.88 & 24.56 & 48.30 & 45.40 & 34.53 \\
XLSR-Conformer-TCM & 3.65 & 32.34 & 31.33 & 9.60 & 10.62 & 43.12 & 41.13 & 26.88 \\
XLSR-Mamba & 19.07 & 38.72 & 44.62 & 28.74 & 28.12 & 46.88 & 45.52 & 37.26 \\
\midrule
FT XLS-R + AASIST (19LA) & 25.07 $\pm$ 3.18 & 45.78 $\pm$ 1.51 & 43.02 $\pm$ 1.34 & 14.75 $\pm$ 3.78 & 22.45 $\pm$ 2.49 & 44.79 $\pm$ 0.85 & 45.36 $\pm$ 0.17 & 36.18 $\pm$ 1.78 \\
FT XLS-R + AASIST (same data) & 0.17 $\pm$ 0.01 & 23.78 $\pm$ 2.90 & 16.57 $\pm$ 3.50 & 29.45 $\pm$ 5.02 & 0.11 $\pm$ 0.01 & 42.85 $\pm$ 1.45 & 42.22 $\pm$ 1.17 & 27.52 $\pm$ 2.28 \\
DPDA-GA-AASIST (same data) & \textbf{0.09 $\pm$ 0.01} & 7.44 $\pm$ 5.23 & 1.98 $\pm$ 2.15 & 10.79 $\pm$ 4.19 & \textbf{0.06 $\pm$ 0.02} & 26.45 $\pm$ 6.90 & 35.69 $\pm$ 7.19 & 15.34 $\pm$ 4.38 \\
XLSR-SLS (same data) & \underline{0.11 $\pm$ 0.05} & 3.29 $\pm$ 1.56 & 0.68 $\pm$ 0.30 & 4.87 $\pm$ 1.69 & \underline{0.07 $\pm$ 0.04} & 18.49 $\pm$ 4.88 & 28.97 $\pm$ 7.93 & 11.07 $\pm$ 2.65 \\
\midrule
Training-free axis score & 0.50 & \textbf{0.46} & \underline{0.61} & \textbf{0.48} & \textbf{0.06} & \textbf{4.32} & \textbf{7.29} & \textbf{3.06} \\
\vocaxislr{} & 0.17 & \underline{1.24} & \textbf{0.58} & \underline{1.05} & \textbf{0.06} & \underline{4.92} & \underline{7.76} & \underline{3.61} \\
\oursrow \textbf{\vocaxis{} (ours)} & 0.30 $\pm$ 0.07 & 3.14 $\pm$ 0.95 & 1.54 $\pm$ 0.46 & 2.56 $\pm$ 1.13 & 0.23 $\pm$ 0.09 & 7.53 $\pm$ 1.38 & 10.99 $\pm$ 1.80 & 5.35 $\pm$ 1.02 \\
\bottomrule
\end{tabular}
\par\vspace{3pt}\noindent\parbox{\textwidth}{\scriptsize \textit{Notes}: Bold: lowest; underline: second lowest. $\pm$: s.d.\ over three seeds. Ties are accounted for when computing the EER.}
\end{table*}

\section{Full Ablation and Axis-Replacement Results}\label{app:ablation_full}
Table~\ref{tab:ablation_full} extends Table~VI of the main paper with results on 21LA and the 21DF progress subset, the fixed-penalty condition ($\lambda=0.1$) and two linear probes trained on 19LA alone. Table~\ref{tab:lambda_pairs} compares the two training sets at each value of $\lambda$. For training on 19LA alone with RawBoost, the selected penalty is $\lambda=0.1$ (8.44\% on \oodseven{}, compared with 14.39\% at $\lambda=0$). Table~\ref{tab:axis_full} gives the results for alternative axes, including randomly re-paired utterances and axis-only classifiers.

\begin{table*}[!t]
\centering
\caption{Component Ablation and Linear Probes on XLS-R 300M (EER in \%, Paired Bootstrap 95\% CIs for Differences in OOD-7 EER Relative to \vocaxis)}
\label{tab:ablation_full}
\scriptsize
\setlength{\tabcolsep}{3.0pt}
\begin{tabular}{lrrrrrl}
\toprule
\textbf{Variant} & \textbf{Params} & \textbf{Sel.\ $\boldsymbol{\lambda}$} & \textbf{21LA} & \textbf{DF pr.} & \textbf{OOD-7} & \textbf{$\boldsymbol{\Delta}$ OOD-7 [95\% CI]} \\
\midrule
\oursrow \vocaxis{} (main configuration) & 24,601 & 0 & 3.19 & 1.16 & 7.95 $\pm$ 0.24 & --- \\
\midrule
\multicolumn{7}{l}{\textit{Whitening}} \\
\quad w/o whitening (raw features) & 24,601 & 0 & 5.34 & 1.71 & 11.59 $\pm$ 0.12 & $+3.65$ $[+3.53, +3.77]$ \\
\quad 4-corpus refs $\to$ 19LA bona fide & 24,601 & 0.01 & 2.49 & 1.58 & 11.60 $\pm$ 0.31 & $+3.65$ $[+3.54, +3.79]$ \\
\multicolumn{7}{l}{\textit{Scoring head}} \\
\quad w/o residual direction (axis only) & 24 & --- & 9.26 & 5.00 & 9.93 $\pm$ 0.10 & $+1.98$ $[+1.84, +2.13]$ \\
\quad Orthogonal residual only & 24,577 & 10 & 7.82 & 2.75 & 22.53 $\pm$ 0.08 & $+14.58$ $[+14.24, +14.88]$ \\
\quad Unconstrained direction (no fixed axis) & 24,577 & --- & 3.22 & 1.65 & 7.65 $\pm$ 0.30 & $-0.30$ $[-0.34, -0.24]$ \\
\multicolumn{7}{l}{\textit{Training data}} \\
\quad w/o reference speech and copies (19LA only) & 24,601 & 0.1 & 3.48 & 1.33 & 8.44 $\pm$ 0.07 & $+0.49$ $[+0.40, +0.60]$ \\
\quad \quad 19LA only, class weights matched$^\dagger$ & 24,601 & 0.1 & 4.12 & 1.68 & 8.76 $\pm$ 0.30 & $+0.81$ $[+0.70, +0.91]$ \\
\quad w/o vocoded copies (keep reference speech)$^\dagger$ & 24,601 & 0.01 & 5.21 & 1.80 & 9.73 $\pm$ 0.91 & $+1.78$ $[+1.67, +1.90]$ \\
\quad w/o reference speech (keep vocoded copies)$^\dagger$ & 24,601 & 0.1 & 3.08 & 1.32 & 8.87 $\pm$ 0.05 & $+0.92$ $[+0.82, +1.02]$ \\
\multicolumn{7}{l}{\textit{Augmentation and layers}} \\
\quad w/o RawBoost & 24,601 & 0.1 & 7.22 & 4.44 & 8.68 $\pm$ 0.13 & $+0.73$ $[+0.62, +0.84]$ \\
\quad all 24 layers $\to$ lower 12 & 12,301 & 0 & 3.60 & 1.65 & 8.25 $\pm$ 0.21 & $+0.30$ $[+0.23, +0.37]$ \\
\quad Fixed $\lambda = 0.1$ & 24,601 & (0.1) & 3.61 & 0.74 & 7.50 $\pm$ 0.17 & $-0.45$ $[-0.52, -0.38]$ \\
\midrule
\multicolumn{7}{l}{\textit{Linear probes trained on 19LA only}} \\
Raw features + LR & 24.6k & --- & 7.63 & 1.34 & 16.52 & --- \\
4-corpus whitening + LR & 24.6k & --- & 10.38 & 4.09 & 14.10 & --- \\
\bottomrule
\end{tabular}
\par\vspace{3pt}\noindent\parbox{\textwidth}{\scriptsize \textit{Notes}: Shaded: main configuration. For penalized variants, we select $\lambda$ separately on $\ddev$ from $\{0, 0.01, 0.1, 1, 10\}$ unless a fixed value is specified. The axis-only and unconstrained product classifiers are unpenalized. $^\dagger$Sample weights rescaled so bona fide speech keeps its 30\% share of training weight in the main configuration. $\pm$: s.d.\ over three seeds.}
\end{table*}

\begin{table}[!t]
\centering
\caption{\vocaxis{} Trained on 19LA Alone and on 19LA + Ref at Matched Values of $\lambda$ (XLS-R 300M, EER \%, Mean $\pm$ s.d.\ Over 3 Seeds; $\Delta$ = 19LA Only $-$ 19LA + Ref on \oodseven, Paired Bootstrap 95\% CI)}
\label{tab:lambda_pairs}
\scriptsize
\setlength{\tabcolsep}{3.0pt}
\resizebox{\columnwidth}{!}{%
\begin{tabular}{lcccrr}
\toprule
 & \multicolumn{2}{c}{\textbf{\oodseven}} & & \multicolumn{2}{c}{\textbf{$\boldsymbol{\ddev}$}} \\
\cmidrule(lr){2-3} \cmidrule(lr){5-6}
\textbf{$\boldsymbol{\lambda}$} & \textbf{19LA only} & \textbf{19LA + Ref} & \textbf{$\boldsymbol{\Delta}$ [95\% CI]} & \textbf{19LA only} & \textbf{19LA + Ref} \\
\midrule
0 & 14.39 $\pm$ 3.83 & 7.95 $\pm$ 0.24 & $+6.44$ $[+6.24, +6.63]$ & 0.991 & 0.064 \\
0.01 & 8.88 $\pm$ 0.03 & 7.48 $\pm$ 0.11 & $+1.40$ $[+1.30, +1.51]$ & 0.159 & 0.067 \\
0.1 & 8.44 $\pm$ 0.07 & 7.50 $\pm$ 0.17 & $+0.95$ $[+0.87, +1.03]$ & 0.157 & 0.081 \\
1 & 8.60 $\pm$ 0.28 & 8.30 $\pm$ 0.11 & $+0.30$ $[+0.23, +0.37]$ & 0.161 & 0.205 \\
10 & 8.99 $\pm$ 0.05 & 8.74 $\pm$ 0.16 & $+0.26$ $[+0.18, +0.33]$ & 0.282 & 0.342 \\
\midrule
$\ddev$-selected & 8.44 ($\lambda\!=\!0.1$) & 7.95 ($\lambda\!=\!0$) & $+0.49$ $[+0.40, +0.60]$ & & \\
\bottomrule
\end{tabular}%
}
\par\vspace{2pt}\noindent\parbox{\columnwidth}{\scriptsize \textit{Notes}: Both configurations use the same reference data to estimate the whitening transforms and vocoder axes. Both use RawBoost and all 24 layers. Only the 19LA + Ref configuration includes reference speech and vocoded copies in classifier training. For each training set, we select the value of $\lambda$ that minimizes the mean development EER over three runs.}
\end{table}

\begin{table}[!t]
\centering
\caption{Effect of Axis Estimation on XLS-R 300M (Mean \oodseven{} EER in \% $\pm$ SD)}
\label{tab:axis_full}
\scriptsize
\setlength{\tabcolsep}{2.0pt}
\resizebox{\columnwidth}{!}{%
\begin{tabular}{lrrrrr}
\toprule
 & & & \multicolumn{2}{c}{\textbf{Full head, 19LA+Ref}} & \textbf{Full head,} \\
\cmidrule(lr){4-5}
\textbf{Axis} & \textbf{$\boldsymbol{|\cos|}$ to $\boldsymbol{\vect{q}_\ell}$} & \textbf{Axis only (24)} & \textbf{$\boldsymbol{\lambda\!=\!0}$} & \textbf{$\boldsymbol{\lambda\!=\!0.1}$} & \textbf{19LA only} \\
\midrule
\oursrow Paired principal direction $\vect{q}_\ell$ & 1 & 9.93 $\pm$ 0.10 & 7.95 $\pm$ 0.24 & 7.50 $\pm$ 0.17 & 8.44 $\pm$ 0.07 \\
Mean paired shift & 0.991 & 9.95 $\pm$ 0.07 & 7.69 $\pm$ 0.34 & 7.57 $\pm$ 0.19 & 8.46 $\pm$ 0.06 \\
Randomly re-matched pairs & $\ge 0.999$ & 10.05 $\pm$ 0.01 & 7.96 $\pm$ 0.24 & 7.49 $\pm$ 0.18 & 8.90 $\pm$ 0.32 \\
Random direction & --- & 35.73 $\pm$ 1.95 & 7.83 $\pm$ 0.20 & 7.58 $\pm$ 0.06 & 12.94 $\pm$ 0.45 \\
No axis (plain linear head) & --- & --- & 8.92 $\pm$ 0.24 & 11.13 $\pm$ 0.77 & 14.88 $\pm$ 0.82 \\
\bottomrule
\end{tabular}%
}
\par\vspace{3pt}\noindent\parbox{\columnwidth}{\scriptsize \textit{Notes}: Shaded: main configuration. $|\cos|$: 24-layer mean. For the axis-only classifiers, we use three training seeds for the principal and mean-shift directions, five permutations for random re-pairing and ten draws for random directions. For the full classifier, we use three training seeds, one permutation in the re-pairing condition and three draws in the random-direction condition. ``19LA only'': trained on 19LA (+RB) alone with whitening/axes from reference speech and vocoded copies; $\ddev$-selected $\lambda$ (0.1 for $\vect{q}_\ell$/mean shift, 0.01 for re-matched/random/plain).}
\end{table}

\section{Diffusion-Vocoder Copies}\label{app:fastdiff}
We resynthesized each of the 11,771 retained reference utterances with the LibriTTS checkpoint of FastDiff using six sampling steps. We resampled the output from 22.05 to 16~kHz and repeated axis estimation and classifier training (Table~\ref{tab:fastdiff}). With HiFi-GAN and SpeechT5 copies used for classifier training, replacing the original axes with FastDiff axes increases the mean \oodseven{} EER from 7.95\% to 8.03\%. With FastDiff copies used for training, the same change increases the mean EER from 8.81\% to 13.44\%. The effect of the vocoder used for axis estimation therefore depends on the vocoder used to generate the training copies.

\section{Additional Diagnostics Cited in the Main Text}\label{app:diag}
Table~\ref{tab:diag} summarizes the additional analyses cited in the main paper.

\raggedbottom
\begin{table}[!ht]
\centering
\caption{Effect of the Vocoders Used for Axis Estimation and Classifier Training (XLS-R 300M, \oodseven{} EER \%)}
\label{tab:fastdiff}
\scriptsize
\setlength{\tabcolsep}{2.8pt}
\resizebox{\columnwidth}{!}{%
\begin{tabular}{llrr}
\toprule
\textbf{Axis estimation} & \textbf{Classifier training} & \textbf{\vocaxis} & \textbf{\vocaxislr} \\
\midrule
\oursrow HiFi-GAN + SpeechT5 & HiFi-GAN + SpeechT5 (main) & 7.95 $\pm$ 0.24 & 8.72 \\
FastDiff & HiFi-GAN + SpeechT5 & 8.03 $\pm$ 0.26 & 8.72 \\
HiFi-GAN + SpeechT5 & FastDiff & 8.81 $\pm$ 0.10 & 11.65 \\
HiFi-GAN + SpeechT5 & FastDiff (bandwidth-matched bona fide speech) & 10.53 $\pm$ 0.26 & 13.86 \\
FastDiff & FastDiff & 13.44 $\pm$ 0.29 & 11.65 \\
\bottomrule
\end{tabular}%
}
\par\vspace{3pt}\noindent\parbox{\columnwidth}{\scriptsize \textit{Notes}: Shaded: main configuration. $\pm$: s.d.\ over three seeds. Mean shift along the HiFi-GAN axis in reference standard deviations: FastDiff $+6.3$, HiFi-GAN $+8.3$, resampling $+0.4$. \vocaxislr{} does not use the estimated axes. Its EER is therefore unchanged when only the vocoder used for axis estimation is varied.}
\end{table}

\begin{table}[!ht]
\centering
\caption{Additional Results Cited in the Main Paper (XLS-R 300M Unless Otherwise Specified)}
\label{tab:diag}
\scriptsize
\setlength{\tabcolsep}{3pt}
\resizebox{\columnwidth}{!}{%
\begin{tabular}{p{0.66\columnwidth}r}
\toprule
\textbf{Setting} & \textbf{Result} \\
\midrule
\multicolumn{2}{l}{\textit{Alternative training-free scores}} \\
Whitened squared norm (4-corpus whitening), \oodseven{} & 49.79 \\
Whitened squared norm (19LA-only whitening), \oodseven{} & 50.55 \\
Leading shift direction without whitening, 24-layer mean, \oodseven{} & 19.99 \\
\quad layers 22--24 individually & 56--58 \\
\quad leading-direction energy share, layers 5/12/19/24 & 21--33\% \\
\midrule
\multicolumn{2}{l}{\textit{Classifier training on reference speech and vocoded copies alone}} \\
Fixed-axis classifier with frozen encoder (first 12 layers, $\lambda=0$, no RawBoost): \oodseven{} / 19LA & 9.68 / 1.77 \\
Fine-tuned XLS-R + AASIST (single seed): \oodseven{} / 19LA & 25.71 / 28.21 \\
\midrule
\multicolumn{2}{l}{\textit{Single layer (training-free axis score, layer 19)}} \\
Lowest / highest EER (WaveFake / ADD22 T1) & 1.89 / 26.40 \\
\midrule
\multicolumn{2}{l}{\textit{ADD hold-out}} \\
\oodseven{} EER with ADD reference data excluded for the three ADD test sets & 8.22 \\
Four non-ADD sets: \vocaxis{} / best released / \vocaxis{} LOO & 4.46 / 6.80 / 5.76 \\
\midrule
\multicolumn{2}{l}{\textit{WavLM-Large without RawBoost ($\lambda$ on $\ddev$)}} \\
21LA / \oodseven{} & 12.31 / 11.66 \\
\midrule
\multicolumn{2}{l}{\textit{Codec shift of 21LA bona fide speech (layer-averaged axis projection)}} \\
\texttt{none} / \texttt{opus} / \texttt{pstn} / \texttt{gsm} & $-0.08$ / $+0.96$ / $+1.19$ / $+1.86$ \\
Simulated \texttt{gsm} on 2,953 reference clips: projection & $0.00 \to +1.71$ \\
\quad Bona fide rejection rate, first 12 layers without RawBoost (full score / $S$ only) & $0.17 \to 13.58$ / $0.16 \to 15.11$ \\
\bottomrule
\end{tabular}%
}
\par\vspace{2pt}\noindent\parbox{\columnwidth}{\scriptsize \textit{Notes}: Unless otherwise indicated, error rates and energy fractions are expressed as percentages. Projections are given in units of the reference standard deviation. Arrows indicate values before and after simulated GSM coding.}
\end{table}

\FloatBarrier

\end{document}